\documentclass[11pt,letterpaper]{article}
\usepackage[margin=1in,top=.94in,bottom=1in]{geometry}
\usepackage[T1]{fontenc}
\usepackage{lmodern,amsmath,amssymb,amsthm,booktabs,xcolor,tikz}
\colorlet{ink}{black}
\colorlet{leaf}{black}
\colorlet{revisiongreen}{black}

\usetikzlibrary{arrows.meta}
\colorlet{muted}{black}
\usepackage[bookmarksopen=true,bookmarksopenlevel=1,colorlinks=true,
  linkcolor=ink,citecolor=leaf,urlcolor=ink,
  pdftitle={Listing Even Cycles \textemdash\space All for the Price of One (Plus Shipping)}]{hyperref}
\usepackage{bookmark}
\newtheorem{thm}{Theorem}
\newtheorem{conjecture}{Conjecture}
\newtheorem{lemma}{Lemma}[section]
\newtheorem{citedthm}[lemma]{Theorem}

\NewCommandCopy\amsproof\proof
\NewCommandCopy\endamsproof\endproof
\RenewDocumentEnvironment{proof}{o}{%
  \amsproof[\normalfont\bfseries\proofname\IfValueT{#1}{ (of #1)}:]%
}{\endamsproof}

\newcommand{\Ot}{\widetilde O_\ell}
\newcommand{\sbnd}{m^{2\ell/(\ell+1)}}
\newcommand{\ct}{c_{2\ell}}

\newcommand{\arxiv}[1]{\href{https://arxiv.org/abs/#1}{arXiv:#1}}
\title{\vspace*{-2.1em}\Large\bfseries Listing Even Cycles --- All for the Price of One (Plus Shipping)}
\hypersetup{pdfauthor={Talya Eden, Asaf Shapira, Shlomo Tauber}}
\author{%
  Talya Eden\thanks{Department of Computer Science and Artificial Intelligence, Bar-Ilan University, Ramat-Gan 52900, Israel. Email: \href{mailto:talyaa01@gmail.com}{\texttt{talyaa01@gmail.com}}. Supported by ISF Grant~2995/26.}
  \and
  Asaf Shapira\thanks{School of Mathematics, Tel Aviv University, Tel Aviv 69978, Israel. Email: \href{mailto:asafico@tau.ac.il}{\texttt{asafico@tau.ac.il}}. Supported in part by ERC Consolidator Grant~863438 and ISF Grant~2995/26.}
  \and
  Shlomo Tauber\thanks{School of Mathematics, Tel Aviv University, Tel Aviv 69978, Israel. Email: \href{mailto:shlomotauber@mail.tau.ac.il}{\texttt{shlomotauber@mail.tau.ac.il}}. Supported by ISF Grant~2995/26.}%
}
\date{\vspace*{-2.7em}}
\begin{document}
\maketitle

\begin{abstract}
Can we list all copies of a fixed even cycle in the best known time to detect one, plus the time to write the output? Vassilevska Williams and Westover (ITCS 2025~[VW25]) asked this question, and Bringmann and Gorbachev (STOC 2025) highlighted the case of $8$-cycles as wide open. Even allowing for extra polylogarithmic factors, the question remained open for $6$-cycles in sparse graphs.

We answer it affirmatively for every fixed $\ell\ge 2$. Our deterministic combinatorial algorithm lists all $c_{2\ell}$ copies of $C_{2\ell}$ in a connected graph with $m$ edges in time
\[
    O_\ell\bigl(m^{2\ell/(\ell+1)}+c_{2\ell}\bigr).
\]
The exponent of $m$ is optimal under a conjecture of Yuster and Zwick dating back to 1994. In fact, we achieve constant worst-case delay after preprocessing in the best known detection time. In particular, we resolve an open problem highlighted by Kadria, Roditty and Vassilevska Williams (ESA 2026) on reporting a prescribed number of copies.

It was shown in~[VW25] that an extremal graph-theoretic conjecture of Jin and Zhou would imply the desired listing bound up to polylogarithmic factors. Relying on a construction of Shangguan and Tamo for the Brown--Erd\H{o}s--S\'os problem, we disprove this conjecture, resolving another open problem posed in~[VW25]. Nevertheless, we obtain the desired listing bound without any logarithmic loss. Our key insight is that the very abundance of paths that makes listing them prohibitively expensive also gives us the flexibility to reroute parts of one path to avoid another. A new generalized Tur\'an bound for paths allows us to exploit this flexibility to find internally disjoint pairs of paths without first listing all the paths.
\end{abstract}

\section{Introduction}\label{sec:intro}
Finding cycles of a given length is one of the most basic and well-studied problems in algorithmic graph theory (see, e.g., \cite{color,AYZ,DKS,YZ} and references therein).\footnote{All graphs are simple and undirected. Copies need not be induced and are distinguished by their edge sets. We work in the word RAM model with $\Theta_\ell(\log n)$ bits per word, enough to address the polynomial space used by the algorithms. For tables indexed by a constant number of vertices, we use direct addressing with lazy initialization. Each access takes constant time without initializing the entire table.} Even cycles are of particular interest in this context, as their existence is guaranteed already in relatively sparse graphs. Indeed, by a classical result of Bondy and Simonovits~\cite{BS}, for every integer $\ell\geq 2$ there exists a constant $K_\ell$ such that every graph on $n$ vertices with at least $K_\ell n^{1+1/\ell}$ edges contains a copy of $C_{2\ell}$. Despite the extensive work on this problem, its computational complexity is still not fully understood, even for cycles as short as six or eight.

In 1994, Yuster and Zwick~\cite{YZ} showed that one can find a copy of $C_{2\ell}$, if one exists, in time $O_\ell(n^2)$. More than two decades later, Dahlgaard, Knudsen and St\"ockel~\cite{DKS} gave an algorithm whose running time, in terms of the number of edges $m$ in the graph, is $O_\ell(\sbnd)$. Observe that the two bounds coincide when $m=\Theta(n^{1+1/\ell})$. Thus, the improvement obtained by Dahlgaard et al.\ is precisely for the range of densities in which the existence of a $C_{2\ell}$ is not guaranteed by the above result of Bondy and Simonovits.

\subsection{Listing Even Cycles}\label{sec:results}
How much longer does it take to \emph{list} all copies of $C_{2\ell}$? More generally, the problem of listing all copies of a fixed graph $H$ in a graph $G$ is closely related to that of enumerating the answers to a conjunctive query in a database,\footnote{See G.~Bagan, A.~Durand and E.~Grandjean, \href{https://link.springer.com/chapter/10.1007/978-3-540-74915-8_18}{\emph{On Acyclic Conjunctive Queries and Constant Delay Enumeration}}, CSL 2007, pp.~208--222.} and has received considerable attention in the fine-grained complexity literature~\cite{AKLS,BFW,BG,JVZ,JX,NNP,SZ,VW}.

Listing all copies of $H$ in $G$ also tells us whether $G$ contains a copy of $H$, and writing the output takes time proportional to its size. For $4$-cycles, Jin and Xu~\cite{JX} showed that these two costs suffice. Abboud, Khoury, Leibowitz and Safier~\cite{AKLS} obtained the same bound up to polylogarithmic factors.

To get a sense of the gap that remained already for $6$-cycles, consider a graph with $m$ edges and at most $m^{3/2}$ copies of $C_6$. By the result of Dahlgaard et al.~\cite{DKS}, we can find a single copy, or determine that none exists, in time $O(m^{3/2})$. The same time would suffice to write down \emph{all} the copies. Yet the best known bound for listing them in terms of $m$ was $\widetilde O(m^{8/5})$~\cite{VW,NNP}.

More generally, Vassilevska Williams and Westover~\cite[Sections~1.1--1.2]{VW} asked the following question for every fixed $\ell\geq 2$ (see also~\cite[pp.~3 and~15]{NNP} and~\cite[Section~4]{PVW}). Bringmann and Gorbachev~\cite[footnote~2]{BG} singled out the case of $8$-cycles as a wide open problem.
\begin{quote}
\itshape
Can we list all copies of $C_{2\ell}$ in the best known time to detect one, plus the time to write the output, up to polylogarithmic factors?
\end{quote}
\noindent We answer this question affirmatively for every $\ell\geq 2$, even without the polylogarithmic overhead.

\begin{thm}\label{thm:main}
For every fixed $\ell\geq 2$, there is a deterministic combinatorial algorithm that, given the adjacency lists of a connected graph $G$ with $m$ edges, lists each copy of $C_{2\ell}$ exactly once in time
\[
O_\ell\left(\sbnd+c_{2\ell}(G)\right),
\]
where $c_{2\ell}(G)$ denotes the number of copies of $C_{2\ell}$ in $G$.
\end{thm}

For an arbitrary $n$-vertex graph the running time is $O_\ell(n+\sbnd+\ct)$. Indeed, in $O(n+m)$ time we can discard isolated vertices and join the remaining components in a chain by at most $m$ bridges, which leaves the set of cycles unchanged.

We further strengthen this result in Theorem~\ref{thm:delay}, where we show that we can enumerate the cycles with constant worst-case delay. A conjecture of Jin and Zhou on supersaturation in unbalanced bipartite graphs would have implied the desired listing bound up to polylogarithmic factors. Somewhat surprisingly, we show that this conjecture is false for every $\ell\geq 3$ (Theorem~\ref{thm:counter}). The key idea underlying our algorithm is to approach the listing problem through a different extremal question, a generalized Tur\'an problem for paths. Our solution to this problem (Theorem~\ref{thm:path}) may be of independent interest.

\paragraph{Comparison with previous work.}
Let us return to the example of $6$-cycles. For a graph with at most $m^{3/2}$ such cycles, Theorem~\ref{thm:main} reduces the running time from $\widetilde O(m^{8/5})$ to $O(m^{3/2})$. More generally, for every $\ell\geq 3$ we obtain a polynomial improvement over the best previously known bound in terms of $m$ whenever the term $\sbnd$ is dominant (see Table~\ref{tab:times}).

\begin{table}[ht]
\centering\small
\renewcommand{\arraystretch}{1.23}
\setlength{\tabcolsep}{3pt}
\begin{tabular*}{.99\linewidth}{@{\extracolsep{\fill}}lcccc@{}}
\toprule
Cycle & \shortstack{Alon et al.~\cite{AYZ}\\{\footnotesize (1997), adapted}}
 & \shortstack{Nakos et al.~\cite{NNP}\\{\footnotesize (2026)}} & This work
 & \shortstack{Dahlgaard et al.~\cite{DKS}\\{\footnotesize (2017)}}\\
\midrule
$C_6$ & $m^{5/3}$ & $m^{8/5}$ & $m^{3/2}$ & $m^{3/2}$\\[-.45ex]
 & & {\scriptsize First due to \cite{VW} (2025)} & & \\[.2ex]
$C_8$ & $m^{7/4}$ & $m^{29/17}$ & $m^{8/5}$ & $m^{8/5}$\\
$C_{10}$ & $m^{9/5}$ & $m^{23/13}$ & $m^{5/3}$ & $m^{5/3}$\\
$C_{12}$ & $m^{11/6}$ & $m^{67/37}$ & $m^{12/7}$ & $m^{12/7}$\\
\bottomrule
\end{tabular*}
\caption{Running times for listing (first three bounds) and detection (last column). We omit the output term for listing and polylogarithmic factors in the first two listing bounds.}
\label{tab:times}
\end{table}

Pant and Vassilevska Williams~\cite[Theorem~1.1]{PVW} gave an $\Ot(n^2+\ct)$ algorithm for listing all copies of $C_{2\ell}$ and asked whether the logarithmic factors can be removed~\cite[Section~4]{PVW}.

\begin{samepage}\tolerance=9999\emergencystretch=3em
For $m\geq K_\ell n^{1+1/\ell}$ the output alone pays for the entire computation. Indeed, for $K_\ell$ sufficiently~large, the supersaturation theorem of Simonovits (see Jiang and Yepremyan~\cite{JY}) gives
\begin{equation}\label{eq:dense}
c_{2\ell}(G)=\Omega_\ell\left((m/n)^{2\ell}\right)
=\Omega_\ell\left(\sbnd\right).
\end{equation}
\end{samepage}
For $m<K_\ell n^{1+1/\ell}$ we have $\sbnd=O_\ell(n^2)$. Thus Theorem~\ref{thm:main} subsumes the recent result of Pant and Vassilevska Williams and removes all logarithmic factors. For every fixed $\varepsilon>0$, the improvement in the input term is polynomial whenever $m\leq n^{1+1/\ell-\varepsilon}$.

\paragraph{On the conditional optimality of our bounds.}
A polynomial improvement in the dependence on $m$ in Theorem~\ref{thm:main} would refute the decision version of a conjecture suggested by Yuster and Zwick~\cite{YZ}, according to which detecting a $C_{2\ell}$ requires $n^{2-o(1)}$ time~\cite[p.~92:2]{VW}.\footnote{To see why a lower bound for detection applies to listing, run the listing algorithm for as long as its running time guarantee allows on a $C_{2\ell}$-free graph. The graph is $C_{2\ell}$-free if and only if the algorithm terminates within this time without reporting a copy.}
Indeed, we can stop reading the adjacency lists and answer yes as soon as we have seen $K_\ell n^{1+1/\ell}$ edges. Otherwise, we apply the reduction above and test the resulting graph if nonempty. A saving of any sufficiently small $\varepsilon>0$ in the exponent of $m$ would thus give a detection algorithm running in time $O_\ell(n^{2-(1+1/\ell)\varepsilon})$.

For odd $\ell\geq 3$, such an improvement by a deterministic combinatorial algorithm would also refute the combinatorial $\ell$-Clique hypothesis~\cite[Theorem~17]{LV}, and for $\ell=3$, the combinatorial Boolean matrix multiplication hypothesis~\cite[Proposition~1]{DKS} (see also~\cite{VWW}).

\subsection{From Listing to Constant Delay}\label{sec:delayintro}
Suppose that $G$ contains a very large number of copies of $C_{2\ell}$ and we are interested in obtaining only a few of them. Theorem~\ref{thm:main} allows the algorithm to spend almost all of its running time before reporting even the first copy.

There are two natural ways to make this requirement precise. In the \emph{reporting} problem we are given a quota $q$ and want $\min\{q,\ct\}$ distinct cycles. In the \emph{enumeration} problem we allow a preprocessing phase and then bound the worst-case \emph{delay} before the first answer, between consecutive answers and after the last answer until termination.

For $C_4$, Jin and Xu~\cite{JX} achieved constant delay after $O(\min\{n^2,m^{4/3}\})$ preprocessing. Jin, Vassilevska Williams and Zhou~\cite[Section~1]{JVZ} asked whether one can enumerate $6$-cycles with polylogarithmic delay after $\widetilde O(n^2)$ preprocessing. Stern and Zamir~\cite{SZ} answered this question affirmatively for every even length up to $16$.

Can we solve the reporting problem in time $\Ot(\sbnd+q)$? Kadria, Roditty and Vassilevska Williams~\cite[discussion after Theorem~4]{KRW} highlighted this question. Bringmann, Fischer and Wang~\cite[Section~8.8]{BFW} asked whether their reduction from enumeration to listing extends to uncolored patterns.

\medskip
\noindent Here, too, we answer the reporting question affirmatively for every fixed even length. Moreover, we obtain constant worst-case delay after preprocessing in the best known detection time.

\begin{thm}\label{thm:delay}
For every fixed $\ell\geq 2$, there is a deterministic combinatorial algorithm that enumerates all copies of $C_{2\ell}$ in a connected graph with $n$ vertices and $m$ edges, each exactly once, with $O_\ell(\min\{n^2,\sbnd\})$ preprocessing time and $O_\ell(1)$ worst-case delay.
\end{thm}

The total time is $O_\ell(\min\{n^2,\sbnd\}+\ct)$. Neither algorithm needs to know $\ct$ in advance.

In particular, we can stop after reporting $\min\{q,\ct\}$ distinct cycles in total time
\[
 O_\ell\left(\min\{n^2,\sbnd\}+\min\{q,\ct\}\right).
\]
Our proof proceeds in the other direction, using reporting to obtain constant delay.

\subsection{Capped Walks and Unbalanced Supersaturation}\label{sec:cappedintro}
To motivate our next two results, consider the following natural approach to listing even cycles. Any $2\ell$-cycle consists of two paths of length $\ell$ with the same endpoints and disjoint interiors. We refer to two such paths as \emph{partners}. Thus, we could list all paths of length $\ell$, group them according to their endpoints and find all pairs of partners within each group. While the last step can be performed efficiently using color-coding~\cite{color,VW}, we may already spend too much time on the first.

To see the difference between $4$-cycles and longer even cycles in this respect, observe that any $k$ distinct paths of length two between $u$ and $v$ give rise to $\binom{k}{2}$ copies of $C_4$. Thus, whenever we encounter many such paths, we can charge the cost of listing them to the cycles they give rise to.

Already for paths of length three this is no longer the case. Consider $K_{2,N}$, and let $u$ and $v$ be the two vertices on the smaller side. For every vertex $x$ on the larger side there are $N-1$ paths of length three from $x$ to $v$, all of which go through $u$. Hence the graph contains $\Theta(N^2)=\Theta(m^2)$ paths of length three and not a single copy of $C_6$.

Do we really need to consider \emph{all} paths of length $\ell$? After all, there are $\ell$ ways to split a $2\ell$-cycle into two such paths, and it suffices to find both paths of any one split. Following Dahlgaard et al.~\cite{DKS}, order the vertices by nondecreasing degree, breaking ties consistently, and call a walk \emph{capped} if its first vertex is the largest along the walk. Starting at the largest vertex of a cycle and walking in either direction up to the opposite vertex gives us two capped paths. On the other hand, in our example of $K_{2,N}$, for $N\geq 3$ none of the paths from $x$ to $v$ described above is capped.

In general, letting $W_\ell(G)$ denote the number of capped walks of length $\ell$ in $G$, Dahlgaard et al.~\cite[Lemma~1]{DKS} showed that if $G$ is $C_{2\ell}$-free and has maximum degree at most $m^{2/(\ell+1)}$, then $W_\ell(G)=O_\ell(\sbnd)$. If we now allow $G$ to contain copies of $C_{2\ell}$, can we charge the additional walks to these copies? Namely, under the same degree restriction, do we have
\begin{equation}\label{eq:capped}
W_\ell(G)=\Ot\left(\sbnd+c_{2\ell}(G)\right)?
\end{equation}
If so, after handling cycles through vertices of higher degree separately, we could simply list all capped paths of length $\ell$ and use color-coding to find all pairs of partners among them~\cite[Lemma~8]{VW}.

\paragraph{Refuting the unbalanced supersaturation conjecture.}
As observed by Jin and Zhou, one way to approach this question is through a generalization of~\eqref{eq:dense} to bipartite graphs. Suppose that the two parts have sizes $a$ and $b$, where $a$ may be much smaller than $b$. How many edges suffice to guarantee at least as many $2\ell$-cycles, up to a constant factor, as we would expect in a random bipartite graph of the same density?

To see what bound we are aiming for, suppose that $a,b\geq\ell$ and include each edge independently with probability $p=m/(ab)$. The expected number of copies of $C_{2\ell}$ is
\[
\Theta_\ell\left(a^\ell b^\ell p^{2\ell}\right)
=\Theta_\ell\left(\frac{m^{2\ell}}{a^\ell b^\ell}\right).
\]
Jin and Zhou conjectured the following (see Vassilevska Williams and Westover~\cite[Conjecture~25]{VW}).

\begin{conjecture}[Jin and Zhou]\label{conj:unbalanced}
Let $G$ be a bipartite graph with parts of sizes $a,b\geq 1$ and $m$ edges. For every integer $\ell\geq 2$, if
\[
m\geq 100\ell\left(a+b+(ab)^{(\ell+1)/(2\ell)}\right),
\qquad\text{then}\qquad
c_{2\ell}(G)=\Omega_\ell\left(\frac{m^{2\ell}}{a^\ell b^\ell}\right).
\]
\end{conjecture}

When $a$ and $b$ are of the same order, we recover the parameters in~\eqref{eq:dense} up to constant factors. The interest in the unbalanced case stems in part from the fact that Conjecture~\ref{conj:unbalanced} would imply~\eqref{eq:capped}, and hence the desired listing bound up to polylogarithmic factors~\cite[Theorem~28 and Corollary~29]{VW}.

The conjecture holds for $\ell=2$~\cite[Proposition~3.4]{NNP}, and a weaker variant for $\ell=3$ sufficed for the $\widetilde O(m^{8/5}+c_6(G))$ bound of~\cite{VW}. For $\ell\geq 3$ and $a\leq b$, Nakos, Ngo and Panayi~\cite[Proposition~4.2]{NNP} proved the conjectured lower bound under the stronger assumption that $m\geq C_\ell ba^{1/\ell}$. Our next result shows that the proposed threshold actually fails for every $\ell\geq 3$, regardless of the multiplicative constant.

\begin{thm}\label{thm:counter}
For every fixed $\ell\geq 3$ and every $K>0$, there is a sequence of bipartite graphs $G$ with parts of sizes $a,b$ and $m$ edges, where $m\to\infty$, such that
\[
m\geq K\left(a+b+(ab)^{(\ell+1)/(2\ell)}\right)
\qquad\text{and yet}\qquad
c_{2\ell}(G)=o\left(\frac{m^{2\ell}}{a^\ell b^\ell}\right).
\]
\end{thm}

Our construction starts with the incidence graph of a sparse hypergraph of Shangguan and Tamo~\cite{ST}, constructed in the context of the Brown--Erd\H{o}s--S\'os problem~\cite{BES,RS}. We replace each vertex corresponding to a hyperedge by many copies with the same set of neighbors. We show in Section~\ref{sec:counter} that, while this introduces many $2\ell$-cycles, their number falls short of the conjectured bound. Whether~\eqref{eq:capped} itself holds remains open.

\subsection{Replaceable Segments and a Generalized Tur\'an Problem}\label{sec:overview}
In light of the above, we take a different approach to listing even cycles. Suppose that we have already found one copy of $C_{2\ell}$. How can we use it to find other copies that share part of the cycle with it?

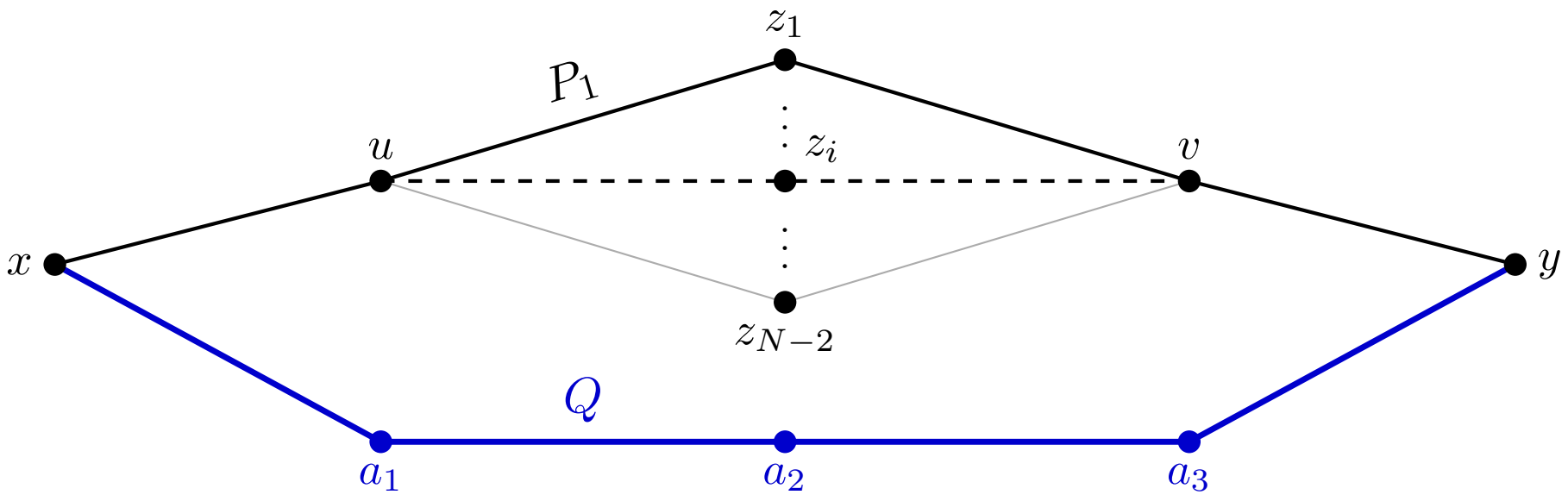
\begin{figure}[ht]
\centering
\begin{tikzpicture}[x=1cm,y=1cm,
  vertex/.style={circle,fill=black,inner sep=1.75pt},
  every label/.style={font=\small,inner sep=2pt}]
\coordinate (x) at (-5.6,0);
\coordinate (y) at (5.6,0);
\coordinate (u) at (-3.1,.64);
\coordinate (v) at (3.1,.64);
\coordinate (first) at (0,1.57);
\coordinate (mid) at (0,.64);
\coordinate (last) at (0,-.29);
\coordinate (a) at (-3.1,-1.36);
\coordinate (b) at (0,-1.36);
\coordinate (c) at (3.1,-1.36);
\draw[gray!65] (u)--(last)--(v);
\draw[thick] (x)--(u)--node[above,sloped] {$P_1$} (first)--(v)--(y);
\draw[thick,dashed] (u)--(mid)--(v);
\draw[line width=1.3pt,blue!80!black] (x)--(a)--node[above,text=blue!80!black] {$Q$} (b)--(c)--(y);
\foreach \p/\pos/\lab in {x/left/x,y/right/y,u/above/u,v/above/v,first/above/z_1,
 mid/above right/z_i,last/below/z_{N-2}}
  \node[vertex,label=\pos:{$\lab$}] at (\p) {};
\foreach \p/\lab in {a/a_1,b/a_2,c/a_3}
  \node[vertex,fill=blue!80!black,label={[text=blue!80!black]below:$\lab$}] at (\p) {};
\node[font=\scriptsize] at (0,1.16) {$\vdots$};
\node[font=\scriptsize] at (0,.23) {$\vdots$};
\end{tikzpicture}
\caption{The solid upper path $P_1$ and the lower path $Q$ (in bold blue) form an $8$-cycle. Replacing $(u,z_1,v)$ by the dashed segment gives the cycle formed by $P_i$ and $Q$. Only the edges used by the displayed paths are shown.}
\label{fig:replacement}
\end{figure}

To motivate this approach, let us revisit $K_{2,N}$, this time in the context of listing $8$-cycles. For $N\geq 12$, the graph contains $\Theta(N^3)$ paths of length four, all of which go through both $u$ and $v$, and hence none of which has a partner. Suppose now that we pick two vertices $x,y$ on the larger side and add a single path $Q$ of length four between them, whose internal vertices are all new (see Figure~\ref{fig:replacement}). Denoting the other vertices on the larger side by $z_1,\ldots,z_{N-2}$, let
\[
P_i=(x,u,z_i,v,y)\quad\text{for }i\in[N-2],
\qquad Q=(x,a_1,a_2,a_3,y).
\]
By adding a single path we have provided each of the $N-2$ paths $P_i$ with a partner.

Suppose that in the course of our algorithm we have found the cycle consisting of $P_1$ and $Q$. How much additional work do we need to do to find all the others consisting of $P_i$ and $Q$? It suffices to go over the common neighbors of $u$ and $v$ and replace $z_1$ by each of them in turn, skipping $x$, $y$ and $z_1$ itself. Since all but three of the neighbors we examine give rise to new cycles, we can afford to examine them all.

More generally, given a segment of length $t\leq\ell$ along a $2\ell$-cycle, we can replace it by any other path of the same length between its endpoints whose internal vertices avoid the remainder of the cycle. When $t=2$, each vertex in the remainder of the cycle rules out at most one such replacement. Already for $t=3$, a single vertex may rule out \emph{all} of them.

This leads us to ask how many paths between a given pair of endpoints must remain after we delete a bounded number of vertices. For distinct vertices $u,v$, let $\mathcal P_t(G;u,v)$ denote the set of simple paths of length $t$ from $u$ to $v$, and let
\[
\tau_t(u,v)=
\min_{\substack{S\subseteq V(G)\setminus\{u,v\}\\ |S|\leq 2\ell}}
\left|\mathcal P_t(G-S;u,v)\right|.
\]
In particular, if $u$ and $v$ are the endpoints of a segment of length $t$ on a $2\ell$-cycle, we can delete the internal vertices of the complementary path. We are then left with at least $\tau_t(u,v)$ choices for the segment, including the original one.

Observe that in the graph illustrated in Figure~\ref{fig:replacement}, even though each $P_i$ has a partner, we have $\tau_4(x,y)=0$, as deleting $u$ and $a_1$ destroys all paths of length four between $x$ and $y$. On the other hand, $\tau_2(u,v)=N-8$ for $N\geq 12$, since we can delete at most eight of the $N$ common neighbors of $u$ and $v$. Thus, it is by looking at the \emph{shorter} segment between $u$ and $v$ that we capture the many ways of obtaining a cycle in this example.

For $1\leq t\leq\ell$, let
\[
P_t(G)=\sum_{u\neq v}\tau_t(u,v),
\qquad
P_{\leq\ell}(G)=\sum_{t=1}^{\ell}P_t(G).
\]
The first sum is over ordered pairs of vertices, and the set of vertices we delete is chosen separately for each pair and each length.

How large can $P_t(G)$ be? Recall that the classical Tur\'an problem for $C_{2\ell}$ asks how many edges an $n$-vertex graph can have without containing a copy of $C_{2\ell}$. In the \emph{generalized Tur\'an problem}~\cite{AS}, we ask how many copies of some other fixed graph we can have under the same restriction. Of particular relevance to us is the case where this graph is a path of length $t$~\cite{GS,GGMV}.

What if we allow the graph to contain $2\ell$-cycles? In the spirit of supersaturation, we may ask how many such cycles are guaranteed by the presence of many paths of length $t$ (see also~\mbox{\cite[Section~6]{GNV}}). In our setting, we have the freedom to count only those paths that remain after a deletion of our choice for each pair of endpoints. Can we use this freedom to bound $P_t(G)$ in terms of the number of edges and the number of $2\ell$-cycles, with only a linear dependence on the latter?

\begin{thm}\label{thm:path}
Fix integers $\ell\geq 2$ and $2\leq t\leq\ell$. For every graph $G$ with at most $m$ edges and maximum degree at most $m^{2/(\ell+1)}$,
\begin{equation}\label{eq:paths}
P_t(G)=O_\ell\left(\sbnd+\ct(G)\right).
\end{equation}
Furthermore, for every $\ell\geq 2$ and every graph $G$,
\[
P_\ell(G)\leq 4\ell\cdot\ct(G).
\]
\end{thm}

To see the second part, fix $u,v$ with $\tau_\ell(u,v)>0$. Deleting the $\ell-1$ internal vertices of any $\ell$-edge path $P$ from $u$ to $v$ leaves a partner for $P$. Charge $P$ to the cycle they form. Each cycle is charged at most $4\ell$ times, once per starting vertex and direction.

The main difficulty lies in bounding the contribution of the shorter paths. Indeed, for $2\leq t<\ell$, two internally vertex-disjoint paths of length $t$ with the same endpoints give us a cycle of length $2t$, whereas we would like to charge them to cycles of length $2\ell$.

Since $P_1(G)=2|E(G)|$, summing~\eqref{eq:paths} over $2\leq t\leq\ell$ gives, under the same degree restriction,
\begin{equation}\label{eq:path-budget}
P_{\leq\ell}(G)=O_\ell\left(\sbnd+\ct(G)\right).
\end{equation}

Thus~\eqref{eq:path-budget} gives the bound sought in~\eqref{eq:capped} for a different quantity. How can we use it without finding a minimizing set for $\tau_t(u,v)$? The key observation is that if every allowed deletion leaves at least half the paths in a family of $t$-edge paths from $u$ to $v$, then the family has size at most $2\tau_t(u,v)$. For fixed ends and positions, we take one alternative segment per middle vertex. Our selection rule ensures that every sufficiently large family so obtained has this property (Lemma~\ref{lem:sweep}).

\subsection{Organization}
Section~\ref{sec:proof-overview} gives an overview of the proofs. In Section~\ref{sec:lists} we show how to find partners and list paths. We use these tools in Section~\ref{sec:cover} to prove Theorem~\ref{thm:main} and in Section~\ref{sec:delay} to obtain constant delay (Theorem~\ref{thm:delay}). In Section~\ref{sec:appendix} we prove the Tur\'an-type bound for paths (Theorem~\ref{thm:path}) used in both algorithms. Finally, Section~\ref{sec:counter} gives the counterexample to Conjecture~\ref{conj:unbalanced} (Theorem~\ref{thm:counter}) and can be read independently.

\section{Proof Overview}\label{sec:proof-overview}
Recall that our goal is to list all copies of $C_{2\ell}$ in time $O_\ell(\sbnd+\ct)$. We start with the listing algorithm and return in Section~\ref{sec:path-idea} to the question of how to bound the number of paths that arise in its analysis.

\subsection{Listing all cycles (Theorem~\ref{thm:main})}\label{sec:strategy}

\paragraph{Vertices of high degree.}
Suppose first that we are interested only in cycles containing a given vertex $v$. Splitting each such cycle at $v$ and the vertex opposite it, we obtain two paths of length $\ell$ with the same endpoints and no internal vertex in common. We refer to two such paths as \emph{partners}. Thus, we would like to perform a BFS-like search from $v$ to depth $\ell$ and, for each vertex reached at this depth, find all pairs of partners among the paths leading to it.

How can we afford to do so when there may be many more paths than cycles? As we show in Section~\ref{sec:lists}, for each vertex reached at depth $j$ we keep constantly many paths that suffice to tell whether any path to it avoids a given set of at most $2\ell-j$ vertices. We also record how the paths were extended, so we can recover \emph{all} paths avoiding the set while scanning each adjacency list only once per depth during the search. Given two such families, we can \emph{join} them, reporting all pairs meeting only at prescribed common endpoints in $O_\ell(1)$ time plus $O_\ell(1)$ per pair.

Thus, apart from reporting the cycles, we spend $O_\ell(m)$ time per starting vertex. Setting $\gamma=m^{1/(\ell+1)}$, we can afford to do this for every vertex of degree greater than $\gamma^2$, since there are at most $2m/\gamma^2$ such vertices and $m^2/\gamma^2=\sbnd$. We delete each of these vertices after processing it and discard any remaining isolated vertices. Throughout the overview we ignore rounding and write $d_v$ for the degree of $v$ in the remaining graph $G'$.

\paragraph{Where should we split a cycle?}
We have $\ell$ choices of a pair of opposite vertices at which to split a cycle, and it suffices to find both halves for one of them. Which pairs can we afford to consider? Call a pair of distinct vertices $(x,y)$ \emph{large} if $d_xd_y\ge\gamma^2$. There are at most
\[
 \frac{1}{\gamma^2}\sum_{x,y}d_xd_y\le\frac{4m^2}{\gamma^2}=4\sbnd
\]
such pairs. This leaves us with two questions. How do we find a cycle if \emph{none} of its pairs of opposite vertices is large? And given the large pairs, how do we find the paths of length $\ell$ between their endpoints that have a partner?

\paragraph{Cycles with no large pair of opposite vertices.}
Consider any split of such a cycle into two halves $P,P'$. Their internal vertices form $\ell-1$ pairs of opposite vertices $(u_i,v_i)$. Hence, writing $\pi(P)=\prod_{v\text{ internal to }P}(d_v/\gamma)$, we have
\[
 \pi(P)\pi(P')=\prod_{i=1}^{\ell-1}\frac{d_{u_i}d_{v_i}}{\gamma^2}<1.
\]
Why is this useful? We claim that we can afford to list \emph{all} paths $P$ of length $\ell$ with $\pi(P)\le1$, and hence find at least one half of \emph{every} split.

To see this, give each edge weight one and extend the resulting walks one edge at a time, allowing extensions at either end. At an endpoint $v$ of a walk of weight $w$, each of the $d_v$ extensions receives weight $w/d_v$. Thus the total weight doubles at each step, counting each walk as many times as it is generated. Regardless of the starting edge and the order of extensions, the weight of a single path $P$ of length $\ell$ is $\gamma^{1-\ell}/\pi(P)$, since we extend it once at each internal vertex.

It therefore suffices to extend at $v$ only if $w/d_v\ge\gamma^{1-\ell}$, a test we can perform before scanning its neighbors. Since the total weight at each step is $O_\ell(m)$, we spend $O_\ell(m\gamma^{\ell-1})=O_\ell(\sbnd)$ time in all, discarding walks that are not paths at the end.

\paragraph{What if we find only one half?}
If both halves of some split are on our list, we can find the cycle by joining paths on the list with the same endpoints. Suppose, then, that for each split we find exactly one half. Write the cycle as $(x_0,\ldots,x_{2\ell-1})$ and let $P_i$ be the half starting at $x_i$ and going clockwise, with indices taken modulo $2\ell$. As we go around the cycle, we must encounter some $P_i$ which is missing from the list but for which $P_{i+1}$ is on the list. Since $P_{i+1}$ is on the list, its complementary half $P_{i+\ell+1}$ is missing as well.

What do the two missing halves have in common? They share the edge $(x_i,x_{i+1})$, and all their internal vertices other than $x_i,x_{i+1}$ can again be paired up into opposite pairs. Hence
\[
  1<\pi(P_i)\pi(P_{i+\ell+1})
      \le \frac{d_{x_i}d_{x_{i+1}}}{\gamma^2}.
\]
Thus, starting from the shared edge with weight $g(x_i,x_{i+1})=\sqrt{d_{x_i}d_{x_{i+1}}}/\gamma$ would give us at least one of the missing halves, and hence the cycle.

Can we afford to start every edge $(u,v)$ with weight $\max\{1,g(u,v)\}$? We need the total initial weight to remain $O_\ell(m)$. We therefore \emph{mark} a vertex $u$ if the sum of $g(u,v)$ over neighbors $v$ with $g(u,v)>1$ is at least $128\ell^4d_u$, and raise the weight only on edges with an unmarked endpoint. Charging each increase to such an endpoint gives the desired bound. We call the paths on this enlarged list \emph{cheap}.

If we still have exactly one cheap half per split, the same argument applies at \emph{every} transition from a noncheap $P_i$ to a cheap $P_{i+1}$. Both ends of $(x_i,x_{i+1})$ must be marked, and since both missing halves have $\pi$-value greater than one,
\[
 1<\pi(P)\le g(x_i,x_{i+1})^2\qquad
 \text{for each }P\in\{P_i,P_{i+\ell+1}\}.
\]

\paragraph{Searching from marked vertices.}
Every remaining cycle with no large opposite pair contains an edge with two marked endpoints whose degrees multiply to more than $\gamma^2$. In particular, one of them has degree greater than $\gamma$. There may still be too many such vertices to afford a linear-time search from each. But recall that we already have one half of every split. How much of the other half do we really need to find?

Let $x_0$ have maximum degree among the marked vertices of the cycle and put $h=d_{x_0}>\gamma$. Reversing direction if necessary, assume that $P_0$ is not cheap, so $P_\ell$ is cheap. We would like to stop one edge short of finding $P_0$, at the end of $Q=(x_0,\ldots,x_{\ell-1})$, and try the missing edge at whichever endpoint of $Q$ has fewer neighbors.

Why does this work? Let $i$ be the last index in $\{0,\ldots,\ell-1\}$ for which $P_i$ is not cheap. Then $P_{i+1}$ is cheap, so both $x_i,x_{i+1}$ are marked and
\[
 1<\pi(P)\le g(x_i,x_{i+1})^2\le(h/\gamma)^2
 \qquad\text{for }P\in\{P_i,P_{i+\ell+1}\}.
\]
We cannot have $i=\ell-1$, since then $d_{x_0}d_{x_\ell}\ge d_{x_{\ell-1}}d_{x_\ell}>\gamma^2$, giving a large opposite pair. Thus $P_{\ell-1}$ and $P_\ell$ are both cheap. Scanning from $x_0$ we will reach $x_{2\ell-1}$ and find $P_{\ell-1}$ on our list, and scanning from $x_{\ell-1}$ we will reach $x_\ell$ and find $P_\ell$.

\paragraph{Restricting the search.}
The same choice of $i$ tells us which edges we can ignore. Since $i\le\ell-2$, the two missing halves together cover $Q$. On an edge $(u,v)$ of $Q$ with two marked ends, $g(u,v)\le h/\gamma$. Otherwise $g(u,v)<\pi(P)$ for the missing half $P$ containing it, or we would have found $P$ starting from this edge. Thus $Q$ survives in the graph $G^{(h)}$ obtained by deleting marked vertices of degree greater than $h$ and edges with $g(u,v)>(h/\gamma)^2$ (Lemma~\ref{lem:cover}).

We therefore search from each marked $r$ of degree at least $\gamma$ to depth $\ell-1$ in $G^{(d_r)}$, completing the paths in $G'$. For each pair $(r,z)$ reached at the last depth we scan the shorter adjacency list just once, joining the family of paths from $r$ to $z$ with the appropriate list of cheap paths for each neighbor.

Writing $R_j$ for the pairs reached at depth $j$, $1\le j<\ell$, our main technical lemma for these searches (Lemma~\ref{lem:scan}) gives
\[
 \sum_{(r,z)\in R_j}\min\{d_z,d_r^{\ell-j}\}=O_\ell(\sbnd+\ct).
\]
For $j<\ell-1$ the minimum is $d_z$, since $d_z\le\gamma^2\le d_r^2$. At the last depth it is precisely the cost of scanning the shorter list.

The very property that prevented us from increasing the weights of all edges incident to $r$ now works in our favor. Fix one path from $z$ to $r$ for each pair. Since $r$ is marked, we can distribute the cost of the pair among extensions to neighbors $y$ of $r$ with $g(r,y)>1$. In Section~\ref{sec:scan} we show how to use these extensions to construct enough cycles to account for the cost in excess of $O_\ell(\sbnd)$.

\paragraph{Cycles with a large pair of opposite vertices.}
We now return to our second question. How do we find all paths of length $\ell$ between large pairs that have a partner? We refer to these paths as \emph{live paths}.

Recall that we cannot afford to search to depth $\ell$ from every vertex. We can, however, afford to search to \emph{half} this depth. Indeed, since $\Delta(G')\le\gamma^2$, even generating all walks up to this length takes only
\[
 O_\ell\bigl(m(\gamma^2)^{\lceil\ell/2\rceil-1}\bigr)=O_\ell(\sbnd)
\]
time in total. This suggests processing each vertex $z$ in turn as the possible \emph{middle} $v_a$ of a path $(v_0,\ldots,v_\ell)$, where $a=\lfloor\ell/2\rfloor$. We call the two subpaths from $z$ to the endpoints the \emph{arms} of the path. While we can afford to generate all the arms, we cannot afford to go over all pairs of arms.

\paragraph{Replaceable segments.}
Suppose first that $\ell=4$ and consider distinct paths $P_i=(x,u,z_i,v,y)$ in the order in which we process their middles, where $(x,y)$ is large. If $P_i$ has a partner, all but at most three of the other paths have the very same partner, since the partner has only three internal vertices. Thus, if any $P_i$ with $i>4$ is live, at least one of the first four is live as well.

This suggests recording $(x,y)$ on a list associated with $(u,v)$ as soon as we find such a live path. After the first four middles we need only consider $(x,y)$ if it appears on the list. Moreover, we can charge all but three visits to this entry to live paths.

What if the segment we wish to replace is longer? Even alternatives through distinct middles may all pass through the same vertex $w$ just before reaching $v$. If $w$ belongs to the partner we wish to preserve, none of them will do. Observe, however, that while processing these earlier middles we could already have replaced a \emph{shorter} segment, ending at $w$ (Figure~\ref{fig:shorter} in Section~\ref{sec:sweep}).

\paragraph{Choosing the segments to replace.}
For each segment $(v_i,\ldots,v_j)$ with $i<a<j$, let its \emph{key} be $\kappa=(i,v_i,j,v_j)$. We count the earlier middles at which a segment with this key was contained in a selected segment. For a path with large endpoints, writing $N_\kappa$ for this count, we select a \emph{shortest} segment for which $N_\kappa\ge(4\ell^2)^{j-i-1}$, or the entire path if there is none.

How do we implement this rule without going over all pairs of arms? For the selection alone we may restrict attention to the arms kept by the search, since we can replace both arms of a live path by kept arms while preserving its endpoints, middle and partner. The kept arms form a tree rooted at the middle. Once we select a segment, we can skip all pairs extending its two sides. Lemma~\ref{lem:sweep} gives a traversal taking $O_\ell(\sbnd)$ time overall plus constant time per selection.

Why a shortest segment? Choose one alternative per middle counted in $N_\kappa$. If too many of them went through the same $w$ at the same position to the right of the middle, the shorter segment ending at $w$ would already have reached its threshold when we made the last of these selections. The same holds on the left, and the middles themselves are distinct. With our choice of thresholds, once a key reaches its threshold at least half the alternatives survive \emph{any} deletion of at most $2\ell$ vertices other than its endpoints (Lemma~\ref{lem:sweep}).

This is where Theorem~\ref{thm:path} comes in. For fixed $i,j$ and $s=j-i$, summing over keys that reach their thresholds gives
\[
 \sum_\kappa N_\kappa\le 2\sum_{u\ne v}\tau_s(u,v)=O_\ell(\sbnd+\ct).
\]
Each key is selected only $O_\ell(1)$ times per middle. All remaining selections are of entire paths, only constantly many per large pair.

\paragraph{Finding the partners.}
When we process $z_1$ in our example, we may not yet have seen the middle of a partner of $P_1$. How then do we know whether to record $(x,y)$ at $(u,v)$?

We make two passes. In the first we keep a short list of possible partners for each large pair. To see why paths selected in their entirety suffice, fix at most $\ell$ forbidden vertices and consider the earliest middle of a path between the pair avoiding them. We may take both arms to be kept. A proper selection on this path would give an earlier alternative avoiding both the forbidden vertices and the rest of the path, a contradiction. Lemma~\ref{lem:lists} lets us preserve this guarantee with constantly many paths per pair.

In the second pass, before testing any pairs at a middle, we collect the endpoints of entire selections and the pairs already recorded at the keys of shorter selections. For each pair we use the first-pass lists to find \emph{all} live paths with these ends and middle, including those whose arms were not kept. We record the pair at the keys of all their proper segments containing the middle in their interior.

Suppose we missed a live path and consider the earliest middle at which this happened. Forbidding the internal vertices of its partner, we can choose a path with kept arms and the same ends, middle and partner. An entire selection would cause us to test its endpoints directly. A shorter selection gives an earlier live path with this key, so we have already recorded the pair. Either way we find the path.

Even unsuccessful tests can be charged to live paths. For each pair recorded at a key that reaches its threshold, at least half the alternatives preserve the partner and avoid the rest of the path. They give distinct live paths, each determining the key and pair for fixed $i,j$.

Finally, for each $x$ we search from $x$ in the union of the live paths starting there, allowing only large opposite pairs. There are at most $4\ell\ct$ live paths, so these graphs have $O_\ell(\ct)$ edges in total. Giving priority to large opposite pairs, then to complementary cheap halves, and breaking ties within each case, we report every cycle once in $O_\ell(\sbnd+\ct)$ total time.

\subsection{Constant delay (Theorem~\ref{thm:delay})}\label{sec:delay-idea}
Suppose that for any $q$ we could find $q$ distinct cycles, or all cycles if there are fewer, in time $O_\ell(\min\{n^2,B\}+q)$, where $B=\sbnd$. How would we obtain constant delay?

Start with $q=\lceil\min\{n^2,B\}\rceil$. While printing the cycles on our list, ask for $2q$ cycles. Even if all $q$ cycles reappear, we obtain at least $q$ new ones unless we have exhausted the output. We append $q$ new cycles and double $q$, or append all remaining cycles and finish. At the start of each full stage at least half the list is still to be printed, so we can spread the $O_\ell(q)$ work, including removing duplicates, over these outputs.

Why not simply stop the listing algorithm after $q$ cycles? Our analysis allows us to spend time linear in $\ct$ before finding even one. Let us separate preparing the searches and joins from retrieving their output. Only the searches from marked vertices and the first pass over the middles have preparation bounds depending on $\ct$.

For the former, varying the threshold for charging extensions to cycles gives $O_\ell(\rho B+\ct/\rho)$ for every $\rho\ge1$. For the latter, sample edges independently with probability $p$. A chosen alternative of length $s$ survives with probability $p^s$, compared with $p^{2\ell}$ for a cycle. Even after seeing the sample, deleting at most $2\ell$ vertices other than the ends destroys only constantly many chosen alternatives per key. Applying Theorem~\ref{thm:path} and working downwards in $s$ gives a saving in the exponent of $\ct$. The sampling is only in the analysis. Together these bounds give preparation time
\[
 O_\ell\bigl(B^\varepsilon(B+\ct)^{1-\varepsilon}\bigr),
 \qquad \varepsilon=2^{1-\ell}.
\]

Can we also stop partway through the second pass? Since we collect the pairs before testing them at each middle, the alternatives paying for the tests go through \emph{earlier} middles. We can therefore charge the scans to live paths already found. Once we have $4\ell q$ live paths, one partner of each gives at least $q$ distinct cycles. Otherwise we join the live paths grouped by their endpoints and execute the other prepared joins as needed. If preparation took $t$ steps, retrieval takes $O_\ell(t+q)$ time (Lemma~\ref{lem:prepare}).

Finally, partition the edges into $2\ell+1$ nearly equal parts and delete each in turn. Every cycle survives at least one deletion. Give each preparation the time allowed by its own edge count with $q$ in place of $\ct$. If all finish in time, retrieve up to $q$ cycles per graph and combine the answers. Otherwise the graph on which we ran out of time has more than $q$ cycles, so we continue with this graph alone. Its edge count drops by a constant factor, and \emph{any} fixed $\varepsilon>0$ makes the budgets summable, giving $O_\ell(B+q)$ time.

When $B>n^2$, we first retain any $\lceil K_\ell n(n^2+q)^{1/(2\ell)}\rceil$ edges, keeping all if there are fewer. For sufficiently large $K_\ell$, supersaturation guarantees at least $q$ cycles whenever we discard edges. This gives the desired $O_\ell(n^2+q)$ bound.

\subsection{A Tur\'an-type bound for paths (Theorem~\ref{thm:path})}\label{sec:path-idea}
Our main technical innovation is to bypass the unbalanced supersaturation conjecture of Jin and Zhou by reducing the analysis of our listing algorithm to a generalized Tur\'an problem for paths. Recall that once a key reaches its threshold, at least half of its alternatives survive \emph{any} deletion of at most $2\ell$ vertices other than its endpoints.

Thus, writing $\tau_t(x,y)$ for the minimum number of $t$-edge paths from $x$ to $y$ left after such a deletion, it suffices to bound $\sum_{x\ne y}\tau_t(x,y)$ in terms of $m$ and $\ct$.

If there is even a \emph{single} path of length $2\ell-t$ from $x$ to $y$, we can delete its internal vertices and charge the surviving paths to cycles. Each cycle is charged at most $4\ell$ times. For $t=\ell$ this suffices. What can we say when $t<\ell$ and there is no such path?

Suppose that we are given a path of length $t<\ell$ from $x$ to $y$. One way of obtaining a path of length $2\ell-t$ is to replace $\ell-t$ of its edges by paths of length three. We call an edge \emph{flexible} if we can make such a replacement while avoiding any prescribed set of at most $2\ell$ vertices other than its endpoints. Giving each flexible edge cost two and every other edge cost one, we see that if there is no path of the desired length between the two endpoints, our path costs at most $\ell-1$.

The counting argument below would give too large an exponent for cost $\ell-1$. How can we save one more unit of cost? Here we use the fact that we need only count $\tau_t(x,y)$ paths, and can choose \emph{which} paths to count.

Fix $x$ and let $Y_x$ consist of the vertices $y\ne x$ for which there is no path of length $2\ell-t$ from $x$ to $y$. Suppose that $y\in Y_x$ shares a neighbor $w\ne x$ with another vertex $y'\in Y_x$. We choose paths from $x$ to $y$ avoiding $w$ and $y'$. If any of them cost $\ell-1$, we could append $(y,w)$ and $(w,y')$ and replace just $\ell-t-1$ flexible edges, reaching the forbidden length at $y'$. If, on the other hand, $y$ has no such shared neighbor, we can simply omit the last edge of every path we count, since its penultimate vertex determines $y$ uniquely in $Y_x$. In either case we encode the chosen paths by distinct walks of cost at most $\ell-2$.

How many such walks can there be? As we explain in Section~\ref{sec:appendix}, by increasing the upper bound $m$ on the number of edges if necessary, we may assume that $\ct\leq\sbnd$. By Lemma~\ref{lem:product} the number of ordered edges of cost one between any two sets $A,A'$ is $O_\ell(m^{1/\ell}\sqrt{|A||A'|})$. For edges of cost two the analogous bound with $m^{2/\ell}$ follows from the maximum degree. Grouping vertices according to the number of ways of taking the last step into a given set, we obtain $O_\ell(m(m^{1/\ell}\log(2m))^q)$ walks of cost $q$. Summing up to $\ell-2$ gives $O_\ell(\sbnd)$, since $1+(\ell-2)/\ell<2\ell/(\ell+1)$.

It remains to explain the bound on edges of cost one. If it failed, we could find a bipartite subgraph with minimum degrees $a,b$ on the two sides satisfying $ab\gg m^{2/\ell}$. Why is a bound on the \emph{product} useful? A single step may offer few choices on one side, but two consecutive steps give $\Omega_\ell(ab)$ choices from either side.

In Section~\ref{sec:product} we again choose a shortest segment, this time measuring the alternatives by their total weight. At each step we avoid a small set witnessing that the preceding edge is not flexible. This leaves only constantly many alternatives for any two-edge segment, so the chosen segment has length $e\ge3$. We can therefore change the last two edges while keeping a nonempty prefix. Each such move takes two steps backwards and two forwards. Writing $\ell-e$ as a sum of twos and at most a single $1$, we use the corresponding moves and return along an $e$-edge path, obtaining more than $\sbnd$ cycles of length $2e+2(\ell-e)=2\ell$, a contradiction.

\subsection{A counterexample to unbalanced supersaturation (Theorem~\ref{thm:counter})}\label{sec:counter-idea}
Let us return to the conjecture of Jin and Zhou, which, if true, would have given the desired listing bound up to polylogarithmic factors. Recall that once a bipartite graph has sufficiently many edges, the conjecture predicts at least as many $2\ell$-cycles, up to a constant factor, as we would expect in a random bipartite graph of the same density.

What does the conjecture say when one side is much larger than the other? Fix $\ell\ge3$ and $K>0$, and let $a$ tend to infinity. For each $a$ we are free to choose $b=b(a)$ as large as we wish. In particular, since $(\ell+1)/(2\ell)<1$, we can take $b$ large enough that
\[
 a+(ab)^{(\ell+1)/(2\ell)}\le b.
\]
Thus, to meet the requirement $m\ge K(a+b+(ab)^{(\ell+1)/(2\ell)})$, it suffices to give every vertex on the larger side the same constant degree $r$, where $r\ge\ell$ and $r>2K$. How should we choose their neighborhoods so as to obtain fewer cycles than predicted?

\begin{figure}[!htb]
\centering
\resizebox{.96\linewidth}{!}{%
\begin{tikzpicture}[x=1cm,y=1cm,font=\small,
  point/.style={circle,fill=black!85,inner sep=2.1pt},
  copy/.style={circle,fill=#1,inner sep=2.3pt},
  link/.style={line width=.85pt,line cap=round},
  cycleedge/.style={line width=1.45pt,line join=round,blue!72!black}]
\definecolor{setA}{RGB}{35,90,178}
\definecolor{setB}{RGB}{0,125,106}
\foreach \shift/\panel in {0/1,8.25/2}{
\begin{scope}[xshift=\shift cm]
\foreach \i in {1,...,5}{\coordinate (p\i) at ({1.38*(\i-3)},0);}
\ifnum\panel=1
\node at (0,1.05) {\textbf{(a)} One vertex per neighborhood};
\coordinate (a) at (-1.38,-1.85);
\coordinate (b) at (1.38,-1.85);
\foreach \i in {1,2,3}{\draw[link,setA] (a)--(p\i);}
\foreach \i in {3,4,5}{\draw[link,setB] (b)--(p\i);}
\node[copy=setA,label={[text=setA]below:$u$}] at (a){};
\node[copy=setB,label={[text=setB]below:$v$}] at (b){};
\else
\node at (0,1.05) {\textbf{(b)} Three copies of each vertex};
\foreach \j in {1,2,3}{
\coordinate (a\j) at ({-2.76+1.12*(\j-1)},-1.85);
\coordinate (b\j) at ({.52+1.12*(\j-1)},-1.85);
\foreach \i in {1,2,3}{\draw[link,setA!34] (a\j)--(p\i);}
\foreach \i in {3,4,5}{\draw[link,setB!70] (b\j)--(p\i);}
}
\draw[cycleedge] (p1)--(a1)--(p2)--(a3)--(p3)--(a2)--cycle;
\foreach \j in {1,2,3}{
\node[copy=setA,label={[text=setA]below:$u_{\j}$}] at (a\j){};
\node[copy=setB,label={[text=setB]below:$v_{\j}$}] at (b\j){};
}
\fi
\foreach \i in {1,...,5}{\node[point,label=above:{$x_{\i}$}] at (p\i){};}
\end{scope}}
\draw[-{Stealth[length=2.5mm]},black!65,thick] (3.35,-.9)--node[above]{$t=3$}(4.9,-.9);
\end{tikzpicture}
}
\caption{Two neighborhoods of size three sharing only $x_3$. The bold dark blue edges form a $6$-cycle. A cycle using copies of both $u$ and $v$ would have to pass through $x_3$ twice.}
\label{fig:duplicate}
\end{figure}
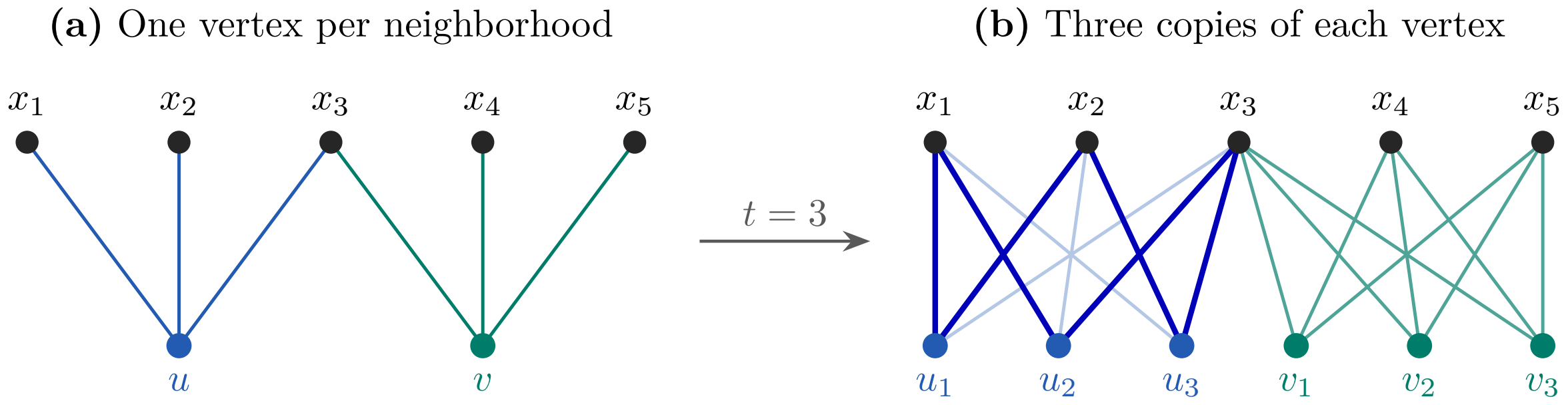

Suppose that for each sufficiently large $a$ we first choose $M=M(a)$ distinct neighborhoods of size $r$ on the smaller side. We then introduce $t$ vertices with each of these neighborhoods (see Figure~\ref{fig:duplicate}). Having chosen the neighborhoods, we can take $t=t(a)$ as large as needed to ensure that $b=Mt$ satisfies the inequality above.

Clearly, we have created many cycles, as each neighborhood gives rise to a $K_{r,t}$. But what if \emph{every} $2\ell$-cycle were contained in one of these copies of $K_{r,t}$? Since $m=rMt$, we would have
\[
 \frac{c_{2\ell}(G)}{m^{2\ell}/(ab)^\ell}
 \le \frac{M r^\ell t^\ell}{(r^2Mt/a)^\ell}
 =\frac{a^\ell}{r^\ell M^{\ell-1}}.
\]
Thus the choice of $t$ does not affect the bound on the ratio. For this ratio to tend to zero as $a\to\infty$, it suffices to find $M=\omega(a^{\ell/(\ell-1)})$ such neighborhoods.

Viewing the neighborhoods as hyperedges on $a$ points, this is precisely what the construction of Shangguan and Tamo provides (Theorem~\ref{thm:hyper}). Indeed, any $i$ distinct hyperedges, $2\le i\le\ell$, cover at least $ir-i+1$ points. A cycle using $i$ distinct neighborhoods would have to switch neighborhoods at least $i$ times as we go around it, each time at a different point common to two neighborhoods. Together they would therefore cover at most $ir-i$ points, a contradiction.

\section{Finding partners and listing paths}\label{sec:lists}

We regard paths as ordered sequences of distinct vertices. To complete an $\ell$-edge path to a $2\ell$-cycle, the other half must avoid its internal vertices. Following Monien's approach to finding paths using representative families~\cite{Monien}, we keep a small sublist of paths for this purpose. The next lemma shows how to do so for every suffix of the list, so that we can resume the search after each path we report.

\begin{lemma}\label{lem:lists}
Let $L$ be an ordered list of $p$ paths of length $j\le\ell$ with common ends. In $O_\ell(p)$ total time we can deterministically find for each suffix a sublist of $O_\ell(1)$ paths containing, for every set $S$ of at most $2\ell-j$ vertices, the \emph{first} path in that suffix avoiding $S$, if one exists.
\end{lemma}
\begin{proof}
Keep the first path $P$ of each nonempty list. For each $v\in V(P)$ recurse on the sublist of paths avoiding $v$, stopping at depth $2\ell-j$. If $P$ meets $S$ at $v$, this sublist already excludes $v$, so its answers to $S\setminus\{v\}$ are exactly the original answers to $S$, in order. Each such step removes one forbidden vertex, so we reach the first answer, if any, within $|S|\le 2\ell-j$ steps. Keeping the selected entries once each in their original order gives a sublist of size at most
\[
   \sum_{i=0}^{2\ell-j}(j+1)^i=O_\ell(1).
\]
Working backwards, prepend each path to the sublist for the next suffix. This preserves every first answer, so we obtain the new sublist in $O_\ell(1)$ time by repeating the construction.
\end{proof}

Start with $L$ and scan its sublist to find the first path avoiding $S$. If found, report it and resume at the suffix just after its position in $L$. Each scan costs $O_\ell(1)$, so reporting all $k$ answers, including checking that there are no more, takes $O_\ell(k+1)$ time.

By extending only a few paths to each vertex, we can find every possible penultimate vertex of a path avoiding $S$. This allows us to list all such paths recursively.

\begin{lemma}\label{lem:search}
Let $G'\subseteq G$ be given by the adjacency lists of $G$ and a constant-time edge membership test for $G'$. Fix $r$ and $j_{\max}\le\ell$. The \emph{state} $(j,v)$ consists of all $j$-edge paths from $r$ to $v$ in $G'$.

For each nonempty state with $j\le j_{\max}$ and any set $S$ of at most $2\ell-j$ vertices, we can list all paths in the state avoiding $S$, each once. For every $p\ge1$, reporting the first $p$ paths, or all of them if there are fewer, takes $O_\ell(p)$ time.

Before seeing $S$, we keep $O_\ell(1)$ paths per state for extension. If any path in the state avoids $S$, so does one kept path. Each path kept at $(j,v)$ with $j>0$ extends a path kept at some $(j-1,u)$ by appending $v$. After $O_\ell(1)$ initialization, preprocessing takes $O_\ell(1)$ time per adjacency entry scanned at nonempty states of depth less than $j_{\max}$, including rejected edges.
\end{lemma}
\begin{proof}
The depth $j$ is the number of edges. At depth zero keep just $(r)$ at $(0,r)$. For $j=1,\ldots,j_{\max}$ scan the neighbors $v$ of $u$ in $G$ from each nonempty $(j-1,u)$. If $(u,v)\in E(G')$, append $v$ to each path kept there that avoids $v$. Group these extensions in a block for $u$ at $(j,v)$. For reporting, store each block and the sublist of Lemma~\ref{lem:lists} for every suffix, with entry positions. Only the sublist for the whole list is kept for extension. Each scan adds $O_\ell(1)$ entries, giving the claimed cost.

Assume $v\notin S$, since otherwise there is no answer. For $(u,v)\in E(G')$, a path at $(j-1,u)$ extends to a simple path avoiding $S$ exactly when it avoids $S\cup\{v\}$. Since $(j-1)+|S\cup\{v\}|\le2\ell$, by induction we kept such a path whenever one exists. Thus every possible $u$ contributes an answer, and Lemma~\ref{lem:lists} preserves one. Taking $S=\varnothing$ finds every nonempty state.

At depth zero report $(r)$ if $r\notin S$. For $j>0$ use the suffix sublists to find the first entry avoiding $S$. If it lies in the block for $u$, recursively list the paths at $(j-1,u)$ avoiding $S\cup\{v\}$, appending $v$ to each. Resume after this block. Each path has a unique penultimate vertex, so is reported once. Each block has bounded size and every recursive call yields output. Thus $p$ answers take $O_\ell(p)$ time, with at most $p$ completed calls and one unfinished call per depth.
\end{proof}

We can list just the paths having a partner or all pairs of partners. In the first case we need only a few paths from the second family.

\begin{lemma}\label{lem:join}
Let $\mathcal P,\mathcal Q$ be families of $i$-edge and $j$-edge paths, respectively. Let $U$ consist of one or two vertices that are ends of every path in both families. Call $P\in\mathcal P$ and $Q\in\mathcal Q$ \emph{partners} if $V(P)\cap V(Q)=U$. Fix a set $S$ of vertices with $i+j+|S|\le2\ell$.

Let $\mathcal P'\subseteq\mathcal P$ consist of $O_\ell(1)$ paths such that for every $T$ with $|T|\le2\ell-i$, if a path in $\mathcal P$ avoids $T$, then so does one in $\mathcal P'$. Define $\mathcal Q'\subseteq\mathcal Q$ similarly with $j$ in place of $i$.
\begin{enumerate}
\setlength{\itemsep}{0pt}
\item If a pair of partners avoids $S$, then such a pair lies in $\mathcal P'\times\mathcal Q'$.
\item Given $\mathcal Q'$ and an algorithm listing the paths in $\mathcal P$ avoiding any $T$ of size at most $2\ell-i$, we can list all $P\in\mathcal P$ avoiding $S$ that have a partner in $\mathcal Q$ avoiding $S$.
\item Given also such an algorithm for $\mathcal Q$ for sets of size at most $2\ell-j$, we can list all ordered pairs of partners avoiding $S$. We call this the \emph{join}.
\end{enumerate}
In (2) and (3) we report each output once and take $O_\ell(p)$ time for the first $p\ge1$ outputs, or all of them if there are fewer, provided the given algorithms have the same guarantees.
\end{lemma}
\begin{proof}
Fix $P\in\mathcal P$ disjoint from $S$. Its partners that avoid $S$ are precisely the paths in $\mathcal Q$ disjoint from $S\cup(V(P)\setminus U)$. This set has size at most $|S|+i\le2\ell-j$. Thus if such a partner exists, we can choose $Q\in\mathcal Q'$. Applying the same argument to $Q$ gives a partner in $\mathcal P'$ avoiding $S$, proving (1).

For (2), take the $Q\in\mathcal Q'$ avoiding $S$ in order. For each, list the paths in $\mathcal P$ avoiding $S\cup(V(Q)\setminus U)$. Report $P$ only at its first such $Q$, checking earlier ones in $O_\ell(1)$ time. Every eligible $P$ is reported once. Each duplicate is charged to an earlier output, at most $|\mathcal Q'|-1$ times per output.

For (3), list all partners of $P$ avoiding $S$ before taking the next $P$ from (2). Each such $P$ yields a pair, so the first $p$ pairs require at most $p$ paths from (2).
\end{proof}

\begin{lemma}\label{lem:through}
Let $G$ have $m$ edges and let $G'\subseteq G$ be given as in Lemma~\ref{lem:search}. Fix a vertex $r$ and a set $A$ with a constant-time membership test. We can list each $2\ell$-cycle in $G'$ through $r$ whose vertex opposite $r$ belongs to $A$ exactly once in $O_\ell(m+c_r)$ time, where $c_r$ is the number of such cycles.
\end{lemma}
\begin{proof}
Apply Lemma~\ref{lem:search} from $r$ to depth $\ell$. For each nonempty state $(\ell,v)$ with $v\in A$, join the state with itself by Lemma~\ref{lem:join}(3) with $U=\{r,v\}$ and $S=\varnothing$. Each pair forms a simple $2\ell$-cycle. Conversely, each required cycle determines $v$ and its two halves uniquely. The join reports both orders, so we keep only the lexicographically increasing one.

Each adjacency list is scanned at most once per depth, so the search takes $O_\ell(m)$ time. There are at most $2m$ nonempty final states, since $v$ must be incident to an edge. The joins report $2c_r$ pairs in all and hence take $O_\ell(m+c_r)$ time.
\end{proof}

\section{Listing all cycles (Theorem~\ref{thm:main})}\label{sec:cover}\label{sec:finish}

The algorithm finds each cycle by splitting it into two paths. Lemma~\ref{lem:cover} tells us where to split, and Lemmas~\ref{lem:sources} and~\ref{lem:large} let us find the required paths without listing all paths of length $\ell$.

We first use Lemma~\ref{lem:through} to list the cycles containing a vertex of large degree. Fix a total order on $V(G)$ and let $\gamma$ be the largest power of four at most $m^{1/(\ell+1)}$. There are at most $2m/\gamma^2$ vertices of degree greater than $\gamma^2$. We can afford a separate search from each of them, since $m^{1/(\ell+1)}<4\gamma$ gives $m^2/\gamma^2\le16\sbnd$.

Let $G'$ be the graph obtained from the input graph $G$ by deleting these vertices and then discarding isolated vertices. We keep $m=e(G)$ and $\ct=\ct(G)$. Thus $e(G')\le m$ and $\Delta(G')\le\gamma^2$. For $v\in V(G')$ let $d_v$ be its \emph{rounded degree}, the largest power of four at most $\deg_{G'}(v)$. Thus $d_v\le\deg_{G'}(v)<4d_v$ and $d_v\le\gamma^2$.

It remains to list the $2\ell$-cycles in $G'$. Two vertices of such a cycle are \emph{opposite} if they are $\ell$ edges apart on it. The two paths between them on the cycle are its \emph{complementary halves}. To find the cycle it suffices to find both halves at one of its $\ell$ pairs of opposite vertices.

This suggests joining the list of $\ell$-edge paths between each pair of vertices with itself by Lemma~\ref{lem:join}(3). However, even going through all pairs can take too long. We therefore begin with pairs for which the product of the rounded degrees is large.

For $u,v\in V(G')$ put $g(u,v)=\sqrt{d_ud_v}/\gamma$. We say that the pair $(u,v)$ is \emph{large} if $u\ne v$ and $g(u,v)\ge1$, that is, if $d_ud_v\ge\gamma^2$. Since $\sum_ud_u\le2m$, we have
\begin{equation}\label{eq:g}
        \sum_{u,v\in V(G')}g(u,v)^2
         =\frac{\bigl(\sum_{u\in V(G')} d_u\bigr)^2}{\gamma^2}
         \le\frac{4m^2}{\gamma^2}=O_\ell(\sbnd).
\end{equation}
Thus there are only $O_\ell(\sbnd)$ large pairs. We can afford to keep a list of paths for each such pair provided we can bound the total size of the lists.

Consider now a cycle with no large pair of opposite vertices. We show that at each pair of opposite vertices at least one of the two halves is inexpensive to find. For an $\ell$-edge path $P$, let $\pi(P)$ be the product of $d_v/\gamma$ over its internal vertices $v$. The internal vertices of any two complementary halves $P,P'$ form $\ell-1$ opposite pairs $(u,u')$, each with $d_ud_{u'}<\gamma^2$. Hence
\begin{equation}\label{eq:halves}
                 \pi(P)\,\pi(P')<1 .
\end{equation}
Thus at least one half satisfies $\pi(P)<1$. To see why such paths are inexpensive to find, start with weight one on each edge and divide the weight of a walk by $d_u$ when extending it at $u$. There are fewer than $4d_u$ choices at this end, so the total weight grows by a factor of at most eight per step, counting both ends. Each internal vertex of $P$ contributes once, giving final weight $\gamma^{1-\ell}/\pi(P)$. Keeping only walks of weight at least $\gamma^{1-\ell}$ lets us find all paths with $\pi(P)\le1$ in $O_\ell(m\gamma^{\ell-1})=O_\ell(\sbnd)$ time.

To apply Lemma~\ref{lem:join}(3), we would like to have both halves on our list for some pair of opposite vertices. We can include more paths by raising the initial weight of certain edges $(u,v)$ to $g(u,v)$ when $g(u,v)>1$. This lets us reach a path through $(u,v)$ even when $\pi(P)$ is as large as $g(u,v)$. To control the total initial weight, we call $u$ \emph{marked} if
\[
     \sum_{v\sim u:\,g(u,v)>1}g(u,v)\ge 128\ell^4 d_u,
\]
where $v\sim u$ means $(u,v)\in E(G')$. We raise the weight only on edges with at least one unmarked end. Charging each increase to such an end keeps the total weight $O_\ell(m)$.

We call $P$ \emph{cheap} if $\pi(P)\le1$ or if $\pi(P)\le g(u,v)$ for some edge $(u,v)$ of $P$ with at least one unmarked end. Lemma~\ref{lem:cheap} shows how to list all cheap paths in $O_\ell(\sbnd)$ time.

Suppose that a cycle has neither a large opposite pair nor two complementary cheap halves. By~\eqref{eq:halves}, exactly one half at each pair of opposite vertices is cheap. In this case we set one edge aside and look for a cheap half and a path of length $\ell-1$ from a marked vertex $r$ with $d_r\ge\gamma$. For $h\ge\gamma$ let $G^{(h)}$ be the subgraph of $G'$ obtained by deleting all marked vertices $u$ with $d_u>h$ and all edges $(u,v)$ with $g(u,v)>(h/\gamma)^2$. We restrict the search from $r$ to $G^{(d_r)}$, keeping the rounded degrees and marks of $G'$. We bound the cost of these searches in Section~\ref{sec:scan}. The following lemma shows that the three cases cover all cycles in $G'$.

\begin{lemma}\label{lem:cover}
Every $2\ell$-cycle in $G'$ has at least one of the following.
\begin{enumerate}
\setlength{\itemsep}{1pt}
\item A large pair of opposite vertices.
\item Two complementary cheap halves.
\item An $(\ell-1)$-edge path in $G^{(h)}$ starting at a marked vertex $r$ with $h=d_r\ge\gamma$, such that deleting \emph{either} end edge of the complementary $(\ell+1)$-edge path gives a cheap half.
\end{enumerate}
If cases 1 and 2 fail, the cycle contains a marked vertex. For any $r$ maximizing $d_r$ among its marked vertices, the first $\ell-1$ edges of the unique noncheap half starting at $r$ give a path as in case 3.
\end{lemma}

In case 2 we join cheap paths with the same ends. In case 3 let $r,z$ be the ends of the shorter path. We can try the missing edge at either $r$ or $z$, since in both cases the remaining $\ell$ edges form a cheap path. Thus we can scan the shorter adjacency list and look up a list of cheap paths for each edge we try.

\begin{lemma}\label{lem:sources}
In $O_\ell(\sbnd+\ct)$ time we can generate the cycles in cases 2 and 3 of Lemma~\ref{lem:cover}, each with multiplicity $O_\ell(1)$. In case 2 we generate each ordered pair of complementary cheap halves once, with both paths starting at the smaller end. In case 3 we generate each cycle once for each choice of the $(\ell-1)$-edge path in part~(3), starting at $r$.
\end{lemma}

It remains to handle case 1. Although there are only $O_\ell(\sbnd)$ large pairs by~\eqref{eq:g}, there may be too many paths between them to list. To find the cycles, we need only those paths that have a partner. We call an $\ell$-edge path from $x$ to $y$ \emph{live} if $(x,y)$ is large and another $\ell$-edge path meets it only at $x,y$. There are at most $4\ell\ct$ live paths, since each is the first half of a cycle with a specified start and direction. For each $x$ we can therefore afford to keep the union of their edges. The difficulty is to find these edges without first listing all the paths between large pairs.

\begin{lemma}\label{lem:large}
In $O_\ell(\sbnd+\ct)$ time we can construct the adjacency lists of subgraphs $G_x\subseteq G'$ with $\sum_x e(G_x)=O_\ell(\ct)$ such that for every large pair $(x,y)$, $G_x$ contains every live path from $x$ to $y$.
\end{lemma}

\begin{proof}[Theorem~\ref{thm:main}]
Assume Lemmas~\ref{lem:cover}, \ref{lem:sources} and~\ref{lem:large}.
Since $G$ is connected, $n\le m+1$ and we can scan the adjacency lists in $O(m)$ time. Process the vertices of initial degree above $\gamma^2$ in the fixed order. At each such vertex apply Lemma~\ref{lem:through} with all opposite vertices allowed, then delete the vertex. Each cycle meeting these vertices is listed once, at the first one it contains. The searches take $O_\ell(m^2/\gamma^2+\ct)$ time. In $O(m)$ time we obtain the remaining graph $G'$ and compute its rounded degrees and marks.

For case 1 construct the graphs $G_x$ by Lemma~\ref{lem:large}. For each $x$ with $e(G_x)>0$ apply Lemma~\ref{lem:through} to the adjacency lists of $G_x$ itself, with starting vertex $x$ and allowed opposite vertices
\[
                    A_x=\{y\in V(G'): x<y,\ d_xd_y\ge\gamma^2\}.
\]
We test membership in $A_x$ in constant time using the rounded degrees in $G'$. If $x<y$ are opposite on a cycle and $(x,y)$ is large, both halves from $x$ to $y$ are live. Thus both lie in $G_x$ and this call finds the cycle. Conversely, every cycle found this way has a large opposite pair in $G'$.

Each cycle occurs once per large opposite pair $x<y$, hence at most $\ell$ times. By Lemmas~\ref{lem:through} and~\ref{lem:large} these calls together cost $O_\ell(\sum_x e(G_x)+\ct)=O_\ell(\ct)$. Recall that the search of Lemma~\ref{lem:search} requires only $O_\ell(1)$ initialization time, so we do not incur an additional $O(n)$ cost for each $G_x$. Generating the cycles in cases 2 and 3 by Lemma~\ref{lem:sources} takes $O_\ell(\sbnd+\ct)$ time. By Lemma~\ref{lem:cover} we have now covered every cycle.

To print each cycle once, use its first applicable case. In case 1 use the lexicographically first large opposite pair $x<y$. In case 2 use the first opposite pair $x<y$ with both halves cheap and take the halves in lexicographic order from $x$ to $y$. If both cases fail, take the first vertex $r$ maximizing $d_r$ among the marked vertices of the cycle and the first $\ell-1$ edges of its unique noncheap half. Lemma~\ref{lem:cover} guarantees this choice, and Lemma~\ref{lem:sources} generates it exactly once. Each test uses only the cycle and the degrees and marks in $G'$, so it takes $O_\ell(1)$ time per occurrence.

Using $m^2/\gamma^2\le16\sbnd$ and collecting all $O_\ell(\ct)$ terms, we obtain
\[
 O_\ell\!\biggl(
   \underbrace{m^2/\gamma^2+m}_{\text{initial steps}}
   +\underbrace{\sbnd}_{\text{building the }G_x}
   +\underbrace{\sbnd}_{\text{cases 2 and 3}}
   +\underbrace{\ct}_{\text{searches and output}}\biggr)
 = O_\ell\bigl(\sbnd+\ct\bigr).\qedhere
\]
\end{proof}

\subsection{Where to split a cycle (Lemma~\ref{lem:cover})}\label{sec:split}
When cases 1 and 2 fail, we move both ends of a half one edge at a time around the cycle. A transition from a noncheap half to a cheap one will give us two adjacent marked vertices.

\begin{proof}[Lemma~\ref{lem:cover}]
Let $C=(x_0,\ldots,x_{2\ell-1})$ be a $2\ell$-cycle in $G'$ for which the first two cases fail, with indices taken modulo $2\ell$. For each $i$ put $P_i=(x_i,x_{i+1},\ldots,x_{i+\ell})$. Then $P_i$ and $P_{i+\ell}$ are complementary halves of $C$. At least one of them is cheap by~\eqref{eq:halves}, and since case 2 fails, exactly one of them is cheap.

We first claim that if $P_i$ is not cheap and $P_{i+1}$ is cheap, then $x_i$ and $x_{i+1}$ are both marked and
\begin{equation}\label{eq:shared}
             1<\pi(P)\le g(x_i,x_{i+1})^2\qquad\text{for each $P\in\{P_i,P_{i+\ell+1}\}$.}
\end{equation}
Indeed, $P_{i+\ell+1}$ is not cheap, since it is complementary to $P_{i+1}$. It shares only the edge $(x_i,x_{i+1})$ with $P_i$ (see {\hypersetup{linkcolor=black}Figure~\ref{fig:shared-edge}}), and the internal vertices of the two paths other than $x_i,x_{i+1}$ form $\ell-2$ pairs of opposite vertices. Since none of these pairs is large, $\pi(P_i)\,\pi(P_{i+\ell+1})\le g(x_i,x_{i+1})^2$. Both factors are larger than one since the paths are not cheap, and this gives~\eqref{eq:shared}. Moreover, one of the factors is at most $g(x_i,x_{i+1})$. The corresponding path contains the edge $(x_i,x_{i+1})$ and is not cheap, so both ends of this edge are marked.

\begin{figure}[htbp]
\centering
\hypersetup{linkcolor=black}
\begin{tikzpicture}[scale=.93,line cap=round,line join=round,
  half/.style={line width=1.25pt},
  opposite/.style={dash pattern=on 3pt off 3pt,line width=.65pt},
  vertex/.style={circle,fill=mhInk,inner sep=1.9pt}]
\definecolor{mhInk}{HTML}{172D43}
\definecolor{mhFirst}{HTML}{205ABB}
\definecolor{mhSecond}{HTML}{00806E}
\definecolor{mhShared}{HTML}{C84B0B}
\definecolor{mhMuted}{HTML}{677587}
\foreach \i in {0,...,7}
  \coordinate (m\i) at ({112.5-45*\i}:2.08);
\draw[thin,draw=mhMuted] (m4)--(m5);
\draw[opposite,draw=mhMuted] (m2)--(m6);
\draw[opposite,draw=mhMuted,preaction={draw=white,solid,line width=3pt}] (m3)--(m7);
\draw[half,draw=mhSecond] (m5)--(m6)--(m7)--(m0);
\draw[half,draw=mhFirst] (m1)--(m2)--(m3)--(m4);
\draw[draw=mhShared,line width=2.7pt] (m0)--(m1) node[midway,above=4pt,font=\small]{shared edge};
\foreach \i in {0,...,7}{
  \node[vertex] at (m\i) {};
  \node at ({112.5-45*\i+12*(\i==0)-12*(\i==1)}:2.51) {$x_{\i}$};
}
\node at (-2.74,0) {$P_5$};
\node at (2.74,0) {$P_0$};
\end{tikzpicture}
\caption{The two noncheap halves in~\eqref{eq:shared} for $\ell=4$ and $i=0$. The dashed lines join opposite vertices. Apart from the factor $g(x_0,x_1)^2$ from the shared edge, the contribution to $\pi(P_0)\pi(P_5)$ is $(d_{x_2}d_{x_6}/\gamma^2)(d_{x_3}d_{x_7}/\gamma^2)<1$.}
\label{fig:shared-edge}
\end{figure}
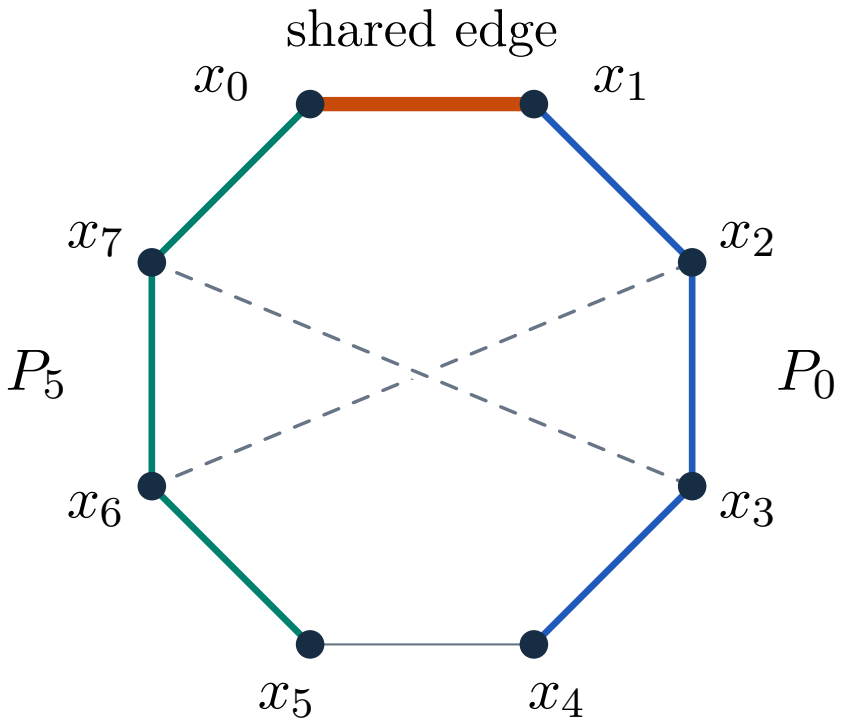

Since exactly one of $P_i$ and $P_{i+\ell}$ is cheap for every $i$, such a transition occurs as we go around $C$. Its shared edge has two marked ends and the product of their rounded degrees is greater than $\gamma^2$. In particular, a marked vertex of $C$ has rounded degree greater than $\gamma$.

We would like to stop one edge short of completing a noncheap half, and then try the missing edge at the endpoint of smaller degree. To ensure that either endpoint will do, let $r$ be any marked vertex of $C$ of maximum rounded degree. Relabel the cycle so that $x_0=r$ and put $h=d_r>\gamma$. Reversing direction if necessary, assume that $P_0$ is not cheap, so $P_\ell$ is cheap. Let $i$ be the last index in $\{0,\ldots,\ell-1\}$ for which $P_i$ is not cheap. Since $P_{i+1}$ is cheap, both $x_i,x_{i+1}$ are marked and~{\hypersetup{linkcolor=black}\eqref{eq:shared}} gives
\[
 1<\pi(P)\le g(x_i,x_{i+1})^2\le(h/\gamma)^2
 \qquad\text{for each }P\in\{P_i,P_{i+\ell+1}\}.
\]
If $i=\ell-1$, then $d_{x_0}d_{x_\ell}\ge d_{x_{\ell-1}}d_{x_\ell}>\gamma^2$, contradicting the failure of case 1. Thus $i\le\ell-2$.

The choice of $i$ has two consequences. First, both $P_{\ell-1}$ and $P_\ell$ are cheap. Hence, having found $Q=(x_0,\ldots,x_{\ell-1})$, we can complete the cycle from either end. Scanning the neighbors of $x_0$ we encounter $x_{2\ell-1}$ and find $P_{\ell-1}$ on the corresponding list. Scanning those of $x_{\ell-1}$ we encounter $x_\ell$ and find $P_\ell$.

Second, the shared edge lies on $Q$. The half $P_{i+\ell+1}$ covers the prefix of $Q$ through $x_{i+1}$ and $P_i$ covers the suffix starting at $x_i$. Consider any edge $(u,v)$ of $Q$. If both ends are marked then $g(u,v)\le h/\gamma\le(h/\gamma)^2$. Otherwise, choose a half $P\in\{P_i,P_{i+\ell+1}\}$ containing this edge. Then $g(u,v)<\pi(P)\le(h/\gamma)^2$, since $P$ is not cheap. Thus no edge of $Q$ is excluded by the weight cutoff. No marked vertex of $Q$ has rounded degree greater than $h$, so $Q$ survives in $G^{(h)}$ as required.
\end{proof}

\subsection{Two searches using cheap paths (Lemma~\ref{lem:sources})}\label{sec:build}

We first construct the lists of cheap paths. Joining two paths on the same list handles case 2. For case 3 we also need to find the shorter paths from marked vertices. We give the algorithm assuming the bound on the cost of these searches and then prove the bound.

\subsubsection{Finding cheap paths and completing cycles}\label{sec:cheap}
\begin{lemma}\label{lem:cheap}
There are $O_\ell(\sbnd)$ cheap paths in $G'$, and we can list each of them once up to reversal in $O_\ell(\sbnd)$ time.
\end{lemma}
\begin{proof}
Give each edge $(u,v)$ initial weight $w(u,v)=g(u,v)$ if $g(u,v)>1$ and at least one end is unmarked, and $w(u,v)=1$ otherwise. Then an $\ell$-edge path $P$ is cheap precisely when $\pi(P)\le w(u,v)$ for some edge $(u,v)$ of $P$. By the definition of a marked vertex, the total initial weight is at most
\[
       m+\sum_{u\text{ unmarked}}\ \sum_{v\sim u:\,g(u,v)>1}g(u,v)\le m+128\ell^4\sum_{u\in V(G')}d_u=O_\ell(m).
\]

Start once from each edge. For every walk with fewer than $\ell$ edges, consider its two ends separately. At an end $x$, test whether the weight of the walk divided by $d_x$ is at least $\gamma^{1-\ell}$. If so, scan the neighbors of $x$, making one extension of this new weight per neighbor (see {\hypersetup{linkcolor=black}Figure~\ref{fig:extension-orders}}). The test is exact since the weights and the threshold are powers of two.

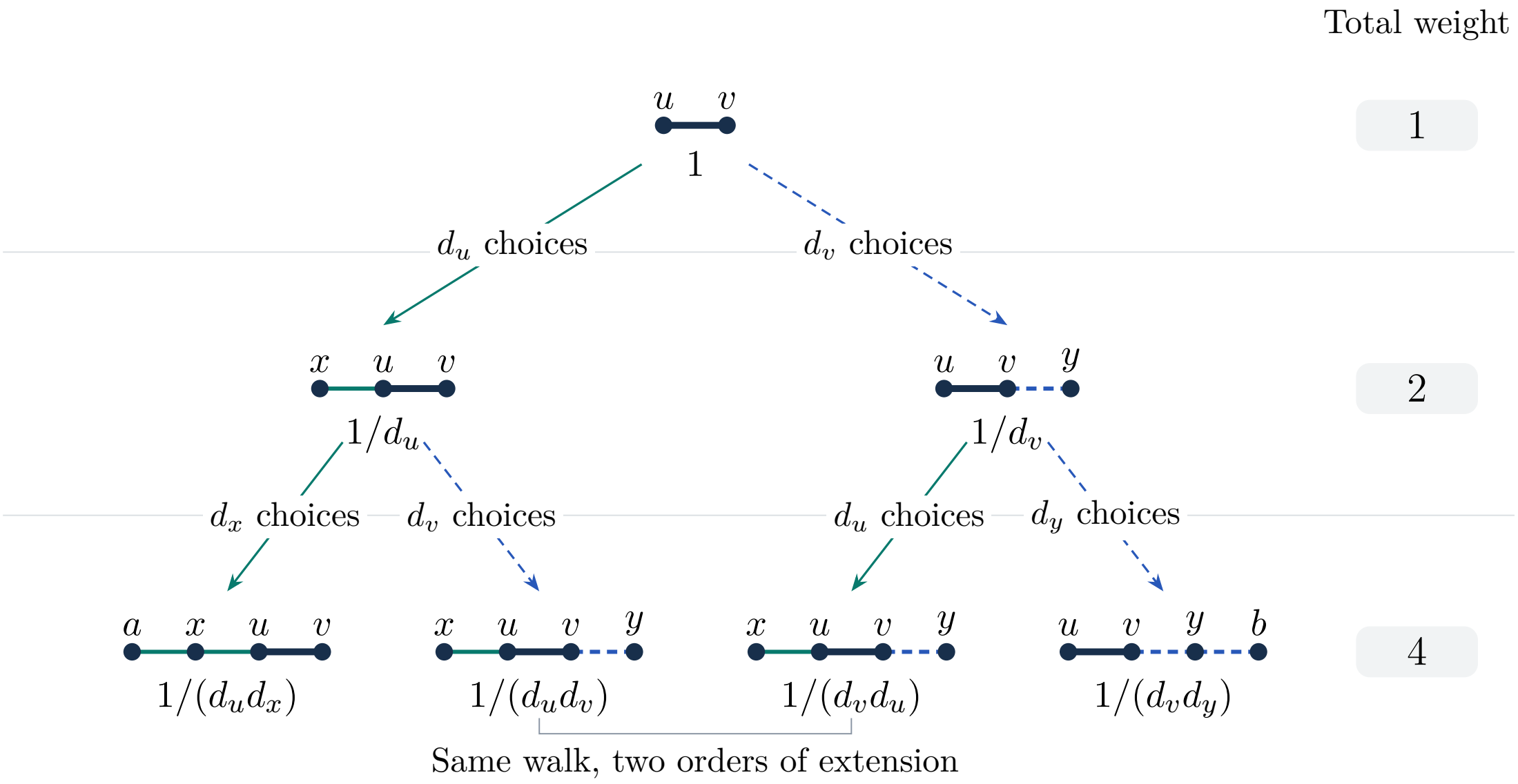
\begin{figure}[htbp]\centering
\resizebox{.89\linewidth}{!}{%
\begin{tikzpicture}[x=1cm,y=1cm,
  leftstep/.style={draw=leftend}, rightstep/.style={draw=rightend,densely dashed}, L/.style={leftstep,line width=1.2pt}, R/.style={rightstep,line width=1.2pt},
  arrow/.style={-{Stealth[length=1.8mm]},line width=.65pt},
  lab/.style={midway,fill=white,inner sep=2pt,font=\small},
  dot/.style={circle,inner sep=1.8pt,fill=base}]
\definecolor{base}{RGB}{24,47,75}
\definecolor{leftend}{RGB}{8,122,109}
\definecolor{rightend}{RGB}{40,88,185}
\newcommand{\walk}[5]{%
  \begin{scope}[shift={(#1,#2)}]
    \foreach \i in {#3,...,#4}{
     \ifnum\i<0 \draw[L] (.65*\i,0)--(.65*\i+.65,0);\fi
     \ifnum\i>1 \draw[R] (.65*\i,0)--(.65*\i-.65,0);\fi}
    \draw[draw=base,line width=2pt] (0,0)--(.65,0);
    \foreach \i/\v in {-2/a,-1/x,0/u,1/v,2/y,3/b}{
      \ifnum\i<#3\relax\else\ifnum\i>#4\relax\else
      \node[dot] at (.65*\i,0) {};
      \node[above=1pt] at (.65*\i,0) {$\v$};
      \fi\fi}
    \node[below=4pt] at ({.325*(#3+#4)},0) {$#5$};
  \end{scope}}
\foreach \h in {-1.3,-4.0}{\draw[draw=base!15,thin] (-7.1,\h)--(8.4,\h);}
\node[font=\small] at (7.4,1.03) {Total weight};
\foreach \h/\w in {0/1,-2.7/2,-5.4/4}{
\node[fill=base!6,rounded corners=4pt,minimum width=1.25cm,font=\large] at (7.4,\h) {$\w$};}
\walk{-.325}{0}{0}{1}{1}
\walk{-3.2}{-2.7}{-1}{1}{1/d_u}
\walk{2.55}{-2.7}{0}{2}{1/d_v}
\walk{-4.475}{-5.4}{-2}{1}{1/(d_u d_x)}
\walk{-1.925}{-5.4}{-1}{2}{1/(d_u d_v)}
\walk{1.275}{-5.4}{-1}{2}{1/(d_v d_u)}
\walk{3.825}{-5.4}{0}{3}{1/(d_v d_y)}
\draw[leftstep,arrow] (-.55,-.40)--node[lab] {$d_u$ choices} (-3.2,-2.05);
\draw[rightstep,arrow] (.55,-.40)--node[lab] {$d_v$ choices} (3.2,-2.05);
\foreach \p/\q/\c/\v in {-3.2/-4.8/leftstep/x,-3.2/-1.6/rightstep/v,3.2/1.6/leftstep/u,3.2/4.8/rightstep/y}{
\draw[\c,arrow] ({\p+0.26*(\q-\p)},-3.25)--node[lab] {$d_{\v}$ choices} (\q,-4.78);}
\draw[thin,draw=base!50] (-1.6,-6.08)--(-1.6,-6.24)--(1.6,-6.24)--(1.6,-6.08);
\node[below,font=\small] at (0,-6.25) {Same walk, two orders of extension};
\end{tikzpicture}
}\caption{The first two steps from an edge of weight one, assuming that all degrees are powers of four and ignoring the cutoff. Each arrow represents all choices at one end. The two central walks coincide but are counted separately.}
\label{fig:extension-orders}
\end{figure}

Counting each walk as often as we construct it, the extensions at either end have total weight less than four times the weight of the walk. Thus the total weight grows by a factor of at most eight per step and remains $O_\ell(m)$. We therefore construct only $O_\ell(m\gamma^{\ell-1})=O_\ell(\sbnd)$ walks over all lengths. Each scanned entry gives a new extension, so the same bound holds for the running time.

Fix an $\ell$-edge path $P$ and one of its edges $(u,v)$. If we grow $P$ from this edge, temporarily ignoring the threshold, we extend at each internal vertex exactly once. The final weight is therefore
\[
          w(u,v)\prod_{x}\frac1{d_x}=\gamma^{1-\ell}\cdot\frac{w(u,v)}{\pi(P)},
\]
where the product is over the internal vertices $x$ of $P$. This is at least $\gamma^{1-\ell}$ if and only if $\pi(P)\le w(u,v)$. Since the weight never increases, we can construct $P$ from this edge whenever the final weight meets the threshold. Thus the simple paths of length $\ell$ that we obtain are exactly the cheap paths. We discard walks with repeated vertices, orient each remaining path from its smaller end in a fixed vertex order and remove repetitions by radix sort in $O_\ell(\sbnd)$ time, since $n=O(m)$.
\end{proof}

For case 3 we search from each marked vertex $r$ with $d_r\ge\gamma$ in $G^{(d_r)}$. For $1\le j<\ell$ let $R_j$ be the set of pairs $(r,z)$ for which this search reaches $z$ at depth $j$, that is, for which there is a $j$-edge path from $r$ to $z$ in $G^{(d_r)}$. We bound the cost of these searches in Section~\ref{sec:scan}.

\begin{lemma}[Search cost]\label{lem:scan}
For every $1\le j<\ell$ we have
\begin{equation}\label{eq:budget}
          \sum_{(r,z)\in R_j} \min\{d_z,d_r^{\,\ell-j}\}=O_\ell(\sbnd+\ct).
\end{equation}
\end{lemma}
For $j\le\ell-2$ the minimum is equal to $d_z$, since $d_z\le\gamma^2\le d_r^2$. Thus we can afford to scan all neighbors of $z$. For $j=\ell-1$ the minimum is $\min\{d_z,d_r\}$, so the bound pays for scanning the shorter of the two adjacency lists. This is why it is important that in case 3 we can complete the cycle from either end of the path.

\begin{proof}[Lemma~\ref{lem:sources}]
We first list all cheap paths using Lemma~\ref{lem:cheap}. We group them by their endpoints, smaller endpoint first, and prepare each of the resulting $O_\ell(\sbnd)$ lists by Lemma~\ref{lem:lists}. To generate the cycles in case 2, we join each list with itself by Lemma~\ref{lem:join}(3), taking $U$ to be its two common ends and $S=\varnothing$. The pairs we obtain are precisely the pairs of complementary cheap halves.

For case 3, we apply Lemma~\ref{lem:search} with depth $\ell-1$ to each marked vertex $r$ with $d_r\ge\gamma$ and the graph $G^{(d_r)}$. To extend the paths in a state $(j,z)$, we scan all neighbors of $z$ in $G'$ and check which of the edges belong to $G^{(d_r)}$. Scanning the neighbors of the vertices $r$ takes $O(m)$ time in total. For $1\le j\le\ell-2$ we scan fewer than $4d_z$ neighbors for each pair $(r,z)\in R_j$, so this takes $O_\ell(\sbnd+\ct)$ time by Lemma~\ref{lem:scan}.

Consider now a pair $(r,z)\in R_{\ell-1}$. Let $a$ be the vertex of smaller degree in $G'$ among $r$ and $z$, where we take $a=z$ if the degrees are equal, and let $b$ be the other one. For each neighbor $v\ne b$ of $a$ in $G'$, we look up the list indexed by $(\min\{b,v\},\max\{b,v\})$. We use the indexed list directly, reversing paths on demand if $v<b$. {\hypersetup{linkcolor=black}We apply Lemma~\ref{lem:join}(3)} with $U=\{b\}$ and $S=\varnothing$ to find all pairs consisting of a path in the state $(\ell-1,z)$ and a cheap path from $b$ to $v$ which share only the vertex $b$. Together with the edge $(a,v)$, each such pair forms a $2\ell$-cycle. Since $a$ has fewer than $4\min\{d_z,d_r\}$ neighbors, the total number of joins is $O_\ell(\sbnd+\ct)$ by Lemma~\ref{lem:scan}.

To see that this generates every choice in case 3, let $(r,\ldots,z)$ be any $(\ell-1)$-edge path on the cycle satisfying part~(3) of Lemma~\ref{lem:cover}, and let $(a,v)$ be the edge at $a$ of the complementary $(\ell+1)$-edge path. Deleting this edge leaves a cheap path from $b$ to $v$, no matter which of $r$ and $z$ is $a$. Hence we find the cycle when we consider the neighbor $v$ of $a$.

For a fixed cycle and a fixed path from $r$ to $z$, the tie rule fixes $a$, hence also $v$ and the cheap path. The join reports this pair once. For each resulting cycle we check in $O_\ell(1)$ time that deleting the other end edge also leaves a cheap path. Thus we retain exactly the choices in case 3.

Even before this last check, each cycle occurs $O_\ell(1)$ times. In case 2 the two paths are determined up to order by a pair of opposite vertices of the cycle. In case 3 they are determined by $r$ and a direction along the cycle. Hence all joins together generate $O_\ell(\ct)$ pairs and take $O_\ell(\sbnd+\ct)$ time by Lemma~\ref{lem:join}.
\end{proof}

\subsubsection{Bounding the searches from marked vertices}\label{sec:scan}
We prove Lemma~\ref{lem:scan} by charging the scans at each depth $j$ to $2\ell$-cycles. For each $(r,z)\in R_j$ we fix one path from $z$ to $r$. Since $r$ is marked, we can extend this path by one more edge in many ways, and we use these extensions to build cycles. For the moment, suppose that we have a family of paths with $e$ edges, and start with one of them, from $x$ to $y$. We take another path in the family from $x$ to $y$, walk back along its last edge, and then replace this edge by a different one, which leads to a new end $y'$. Each such replacement adds two edges. After $\ell-e$ replacements we return to $x$ along a path in the family. Provided that we avoid the vertices already used, except for the final return to $x$, this gives a cycle of length $2e+2(\ell-e)=2\ell$.

To avoid the vertices already used, we need many options at every step. We assign a weight to each extension and apply Lemma~\ref{lem:keep} to retain a fixed fraction of the weight both for prescribed ends and for a prescribed prefix. We must also ensure that the alternatives do not all pass through the same internal vertex. We call a suffix of length $s$ from $x$ to $y$ heavy if the total weight of all extensions starting at $z$ whose last $s$ edges form a path from $x$ to $y$ is at least a prescribed threshold. For fixed $z$ and $y$, this threshold grows by a factor of $64\ell^4$ with each additional edge of the suffix. We use the shortest heavy suffix of each heavy extension. Prescribing an internal vertex at a given position in this suffix leaves little weight, since otherwise a shorter suffix would be heavy. The extensions that are themselves light have small total weight. Finally, the cycle we build from a suffix need not contain $z$, so we have to bound the total charge to the same cycle over all possible $z$. This is where we use the restriction to $G^{(d_r)}$.

\begin{lemma}\label{lem:keep}
Let $\Omega$ be a finite set whose elements have positive weights, and consider at most three partitions of $\Omega$ into classes. Let $\eta>0$, and suppose that $\mathcal A\subseteq\Omega$ has at least a $4\eta$ fraction of the total weight. Then there is $\mathcal F\subseteq\mathcal A$ with at least an $\eta$ fraction of the total weight, which contains at least an $\eta$ fraction of the weight of every class that it meets.
\end{lemma}
\begin{proof}
Start with $\mathcal F=\mathcal A$. As long as $\mathcal F$ meets some class but contains less than an $\eta$ fraction of its weight, remove the elements of this class from $\mathcal F$. Each class is removed at most once, so for each partition we remove at most an $\eta$ fraction of the total weight. Hence at least a $4\eta-3\eta=\eta$ fraction remains.
\end{proof}

\begin{proof}[Lemma~\ref{lem:scan}]
Fix $1\le j<\ell$. We may assume that $R_j$ is nonempty. For $(r,z)\in R_j$ let $\alpha(r,z)=\min\{d_z,d_r^{\,\ell-j}\}$ be its cost, and fix a $j$-edge path $P_{rz}$ from $z$ to $r$ in $G^{(d_r)}$. An \emph{extension} is a path obtained by adding to some $P_{rz}$ an edge $(r,y)$ of $G'$ with $g(r,y)>1$ and $y\notin V(P_{rz})$. The edge $(r,y)$ need not belong to $G^{(d_r)}$. The extension is determined by $z,r,y$, and we give it weight
\[
                         \alpha(r,z)\frac{g(r,y)}{d_r}.
\]
Since $d_y\le\gamma^2$, we have $g(r,y)\le\sqrt{d_r}\le d_r$, so this weight is at most $\alpha(r,z)$. As $r$ is marked and at most $\ell$ of its neighbors lie on $P_{rz}$, the extensions of $P_{rz}$ have total weight at least $(128\ell^4-\ell)\alpha(r,z)\ge64\ell^4\alpha(r,z)$. Writing $W$ for the total weight of all extensions, we obtain
\[
      64\ell^4 \sum_{(r,z)\in R_j}\alpha(r,z)\le W.
\]
It therefore suffices to prove that $W=O_\ell(\sbnd+\ct)$.

Index the vertices of an extension by $0,\ldots,j+1$, with $z$ at position $0$ and $y$ at position $j+1$. For $1\le s\le j+1$ let $x$ be the first vertex of its $s$-edge suffix. We say that this suffix is \emph{heavy} if the extensions from $z$ to $y$ which have $x$ at the same position have total weight at least $(64\ell^4)^{s-1}g(z,y)^2$. Otherwise it is \emph{light}. A suffix with one edge is not heavy. Indeed, $z$, $x=r$ and $y$ determine the extension, and its weight divided by $g(z,y)^2$ is
\[
   \frac{\alpha(r,z)g(r,y)}{d_r g(z,y)^2}
   =\frac{\alpha(r,z)}{d_zg(r,y)}<1,
\]
since $\alpha(r,z)\le d_z$ and $g(r,y)>1$. The extensions which are not heavy themselves have total weight at most
\[
     (64\ell^4)^j\sum_{z,y}g(z,y)^2=O_\ell(\sbnd)
\]
by~\eqref{eq:g}, since a full extension starts at $z$. If these extensions account for at least half of $W$, we are done.

Suppose then that the heavy extensions have total weight at least $W/2$. Consider the shortest heavy suffix of each of them. For some $2\le e\le j+1$, the family $\mathcal A$ of extensions for which this suffix has $e$ edges has weight at least $W/(2\ell)$. This suffix starts at position $i=j+1-e$.

We partition the extensions in two ways, first by $z,x,y$, where $x$ is the vertex at position $i$, and second by $z,r$, which fix the prefix $P_{rz}$. Apply Lemma~\ref{lem:keep} with $\eta=1/(16\ell^2)$, as $W/(2\ell)\ge4\eta W$, and let $\mathcal F\subseteq\mathcal A$ be the resulting family.

Consider a class meeting $\mathcal F$ and a set of at most $2\ell$ forbidden vertices. In a class of the first type, we forbid these vertices strictly between $x$ and $y$ on the suffix. In a class of the second type, we forbid them only as the last vertex $y$. We claim that the remaining members of $\mathcal F$ in the class still have at least an $\eta/2$ fraction of its weight.

Indeed, a class of the first type contains a heavy suffix, so its weight is at least $(64\ell^4)^{e-1}g(z,y)^2$. If a member of $\mathcal F$ in this class has a vertex $w$ at a given internal position of the suffix, then the shorter suffix from $w$ to $y$ is light. Thus all such members together weigh at most $(64\ell^4)^{e-2}g(z,y)^2$. A class of the second type has weight at least $64\ell^4\alpha(r,z)$, and fixing $y$ leaves at most one extension, of weight at most $\alpha(r,z)$. In either case, each choice of a vertex and a position excludes at most a $1/(64\ell^4)$ fraction of the class weight. Altogether we lose at most a $2\ell^2/(64\ell^4)=\eta/2$ fraction, proving the claim.

We now build a cycle. Put $p=\ell-e$. Choose any extension in $\mathcal F$ with parameters $z,r_0,y_0$ and follow its last $e$ edges from $x$ to $y_0$. For $k=1,\ldots,p$, do the following.
\begin{enumerate}
\item Choose an extension in $\mathcal F$ with the same $z,x$ and current end $y_{k-1}$. Follow its last edge backwards from $y_{k-1}$ to its penultimate vertex $r_k$.
\item Choose an extension of $P_{r_kz}$ in $\mathcal F$ and follow its last edge from $r_k$ to its end $y_k$.
\end{enumerate}
Finally choose an extension in $\mathcal F$ with the same $z,x$ and end $y_p$. Write $r_{p+1}$ for its penultimate vertex and follow its last $e$ edges backwards to $x$. Each class we use contains the preceding extension. In particular, fixing $z,r_k$ fixes $x$ as well. At each move we require only the newly traversed vertices to avoid those already used, except for the final return to $x$. The claim guarantees these choices, including the whole interior of the return path. We have constructed a simple cycle of length $e+2p+e=2\ell$.

We give each construction the weight of its first extension multiplied by a factor for each subsequent choice. When we choose $y_k$ for $1\le k\le p$, we multiply by the weight of the new extension divided by $\alpha(r_k,z)$. When we choose $r_k$ for $1\le k\le p+1$, including the return, we multiply by the weight of the new extension divided by $g(z,y_{k-1})^2$. For fixed $z$, the last edge determines the extension. The available extensions have total weight at least $(\eta/2)\alpha(r_k,z)$ when choosing $y_k$ and at least $(\eta/2)g(z,y_{k-1})^2$ when choosing $r_k$, by the claim. Thus the factors sum to at least $\eta/2$ at each step. Since the initial choices weigh at least $\eta W$, all constructions together have weight at least
\[
           \eta W\left(\frac{\eta}{2}\right)^{2p+1}=\Omega_\ell(W).
\]
It remains to show that the constructions giving any one cycle have total weight $O_\ell(1)$.

For $0\le k\le p$, pair the factors for the two steps $r_k\to y_k\to r_{k+1}$, first factoring $\alpha(r_0,z)$ out of the initial weight. Since $g(u,v)=\sqrt{d_ud_v}/\gamma$, each pair contributes
\[
 \frac{g(r_k,y_k)}{d_{r_k}}\,
 \frac{\alpha(r_{k+1},z)g(r_{k+1},y_k)}{d_{r_{k+1}}g(z,y_k)^2}
 =\frac{\alpha(r_{k+1},z)}{d_z\sqrt{d_{r_k}d_{r_{k+1}}}}.
\]
Thus the weight of a construction is exactly
\begin{equation}\label{eq:cycleweight}
   \frac{1}{\sqrt{d_{r_0}d_{r_{p+1}}}\;\prod_{k=1}^{p} d_{r_k}}\cdot
   \frac{\prod_{k=0}^{p+1}\alpha(r_k,z)}{d_z^{\,p+1}} .
\end{equation}
Let $h$ be the smallest of $d_{r_0},\ldots,d_{r_{p+1}}$. The first fraction in~\eqref{eq:cycleweight} is at most $h^{-(p+1)}$. In the second, one of the costs is at most $\min\{d_z,h^{\ell-j}\}$ and the others are at most $d_z$. Since $p+1=\ell-j+i$, the weight is at most
\[
     \frac{\min\{d_z,h^{\ell-j}\}}{h^{\ell-j+i}}
          \le \frac{\min\{d_z,h\}}{h^{i+1}} .
\]

Fix a cycle and one of its $4\ell$ choices of a starting vertex $x$ and a direction. The positions of all $r_k$ and $y_k$ are fixed, so $h$ is fixed as well. For each $z$ the last edges now determine every extension, giving at most one construction. Take the first $k$ with $d_{r_k}=h$. The first $i$ edges of $P_{r_kz}$ form a path from $z$ to $x$ in $G^{(h)}$. Reversing this prefix gives an $i$-edge walk from $x$ to $z$. Distinct choices of $z$ give distinct walks.

To sum over these walks we claim that for every $u\in V(G^{(h)})$,
\begin{equation}\label{eq:tel}
   \sum_{v:\,(u,v)\in E(G^{(h)})}\min\{d_v,h\}\le(4+128\ell^4)\,h\,\min\{d_u,h\}.
\end{equation}
Recall that $u$ has fewer than $4d_u$ neighbors. This suffices if $d_u\le h$. If $d_u>h$, then $u$ is unmarked, since it survived in $G^{(h)}$. Its neighbors $v$ in $G^{(h)}$ with $g(u,v)\le1$ satisfy $d_v\le\gamma^2/d_u$, so they contribute at most $4\gamma^2\le4h^2$. Its other neighbors satisfy $g(u,v)\le(h/\gamma)^2$, and so $d_v=\gamma^2g(u,v)^2/d_u\le h^2g(u,v)/d_u$. Since $u$ is not marked, they contribute at most $128\ell^4 h^2$. This proves~\eqref{eq:tel}.

Applying~\eqref{eq:tel} once for each of the $i$ steps gives
\[
  \sum_{\substack{(v_0,\ldots,v_i)\text{ a walk in }G^{(h)}\\v_0=x}}
       \min\{d_{v_i},h\}
    \le (4+128\ell^4)^i h^i\min\{d_x,h\}
    =O_\ell(h^{i+1}).
\]
Dividing by $h^{i+1}$ bounds the weight for each start and direction by $O_\ell(1)$. Thus all constructions together weigh $O_\ell(\ct)$, whereas their total weight is $\Omega_\ell(W)$. This gives $W=O_\ell(\ct)$ in the heavy case and completes the proof of~\eqref{eq:budget}.
\end{proof}

\subsection{Listing the cycles through large pairs (Lemma~\ref{lem:large})}\label{sec:large}
We turn to case 1 of Lemma~\ref{lem:cover}. For each $x$ we will construct $G_x$ by finding all live paths starting at $x$ and retaining their edges. We organize the search by the middle vertex of a path. Theorem~\ref{thm:path}, proved in Section~\ref{sec:appendix}, bounds the number of alternatives we need to consider.

\subsubsection{Choosing segments through a middle vertex}\label{sec:sweep}
Put $a=\lfloor\ell/2\rfloor$. The \emph{middle} of an $\ell$-edge walk $(v_0,\ldots,v_\ell)$ is $v_a$. In the selection procedure, a \emph{segment} is a contiguous subwalk $(v_i,\ldots,v_j)$ with $i<a<j$. Its \emph{key} is $\kappa=(i,v_i,j,v_j)$ and its length is $s=j-i$. The whole walk is a segment. In a path we may replace a segment by a path with the same key if its interior avoids the rest of the path.

The two \emph{arms} of a path are its subpaths from the middle $z$ to the ends. From each $z$ we search to depth $\ell-a$ by Lemma~\ref{lem:search}. Since $\Delta(G')\le\gamma^2$, this takes $O_\ell(m\gamma^{2\lceil\ell/2\rceil-2})=O_\ell(\sbnd)$ time in total, even counting walks. If a path with middle $z$ avoids a set of at most $\ell$ vertices, Lemma~\ref{lem:join}(1) with $U=\{z\}$ gives such a path with the same ends and middle and both arms kept in the search.

Even though we can afford all these searches, we cannot afford to inspect every pair of arms. How can we skip pairs without missing a live path?

The key observation is that we can often replace a segment of a live path by one through an earlier middle. For example, let $\ell=4$, fix a large pair $(x,y)$ and consider $P_t=(x,u,z_t,v,y)$, $1\le t\le k$, with distinct middles processed in this order. If $P_k$ has a partner $Q$, so does every $P_t$ with $z_t\notin V(Q)$. Since $Q$ has only three internal vertices, for $k\ge5$ at least one of $P_1,\ldots,P_4$ has the same partner. This suggests remembering $(x,y)$ at $(u,v)$ when we find such a live path, so we can test the remembered pairs at $z_k$. Section~\ref{sec:passes} shows how to do this even if the middle of $Q$ comes last.

\begin{figure}[htbp]
\centering
\foreach \panel in {1,2}{%
\begin{minipage}{.48\linewidth}\centering
\begin{tikzpicture}[x=.95cm,y=.88cm,every node/.style={font=\small},
  dot/.style={circle,inner sep=1.55pt,fill=black},line cap=round,line join=round]
\definecolor{altorange}{HTML}{C45C08}
\definecolor{altgreen}{HTML}{007568}
\foreach \p/\xx/\yy in {x/0/0,u/1/0,up/2/1.3,z/3/1.3,vp/4/1.3,v/5/0,y/6/0,w/4/-.65,c/1/-2.6,d/2.6/-2.6,e/4.7/-2.6,f/5.5/-2.6}
  \coordinate (\p) at (\xx,\yy);
\ifnum\panel=1
  \tikzset{main/.style={draw=black},partner/.style={draw=blue!75!black,thick},
    other/.style={draw=altorange,thick,dashed},tail/.style={other}}
\else
  \tikzset{main/.style={draw=black!30},partner/.style={draw=blue!25,thick},
    other/.style={draw=altgreen,line width=1.4pt},tail/.style={draw=gray,thin,dotted}}
\fi
\draw[main] (x)--(u)--(up)--(z)--(vp)--(v)--(y);
\draw[partner] (x)--(c)--(d)--(w)--(e)--(f)--(y);
\draw[tail] (w)--(v);
\foreach \i/\yy in {1/.25,2/-.65,k/-1.55}
  \draw[other] (u)--(2,\yy) node[dot,label=above:{$u_{\i}$}]{}--(3,\yy) node[dot,label=above:{$z_{\i}$}]{}--(w);
\foreach \p/\lab in {x/x,u/u,up/u',z/z,vp/v',v/v,y/y}
  \node[dot,label=above:{$\lab$}] at (\p){};
\foreach \p in {c,d,e,f}\node[dot,fill=blue!70!black] at (\p){};
\node[dot,label=right:{$w$}] at (w){};
\node at (1.8,-2.94) {$Q$};
\end{tikzpicture}

\small\ifnum\panel=1 (a) Alternatives from $u$ to $v$\else (b) Alternatives from $u$ to $w$\fi
\end{minipage}%
}
\caption{In (a) all the dashed alternatives meet the partner $Q$ at $w$. In (b) the shorter segments drawn in bold green have $w$ as an endpoint.}
\label{fig:shorter}
\end{figure}
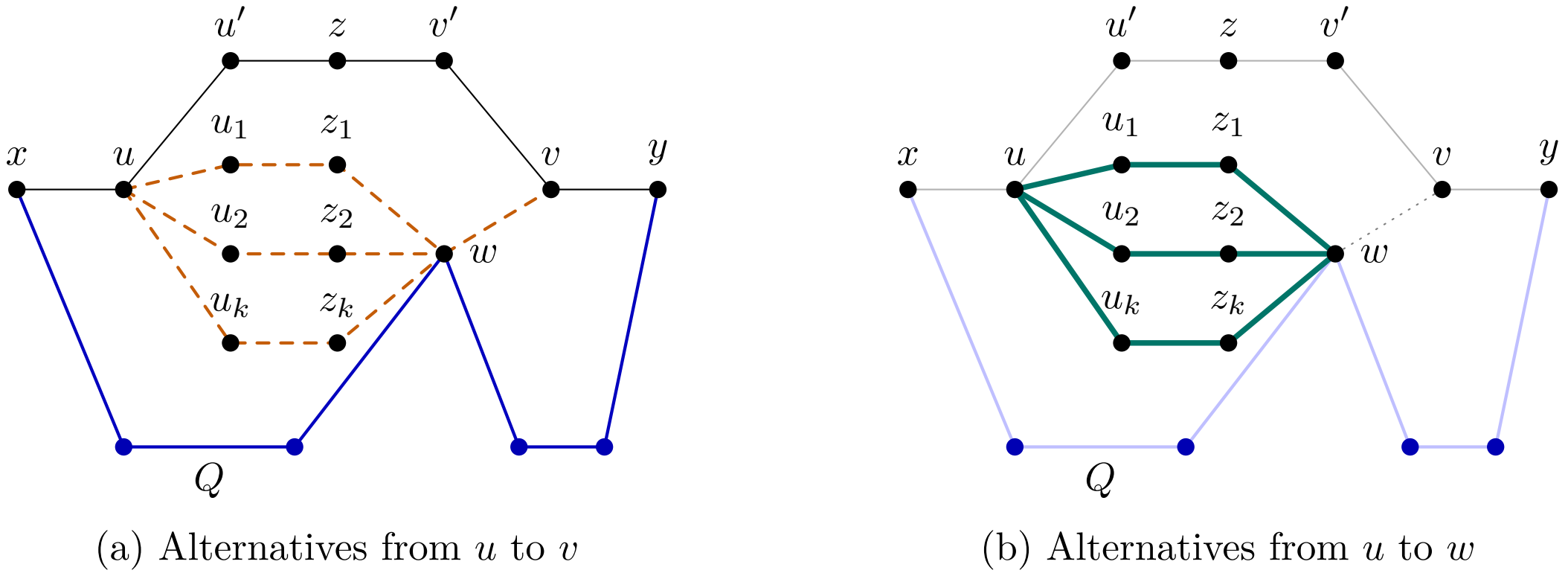

To see the difficulty with longer segments, let $\ell=6$ and suppose we wish to replace the indicated segment of a path $P$ with partner $Q$,
\[
 P=(x,\underbrace{u,u',z,v',v}_{\text{length four}},y).
\]
Suppose that at earlier middles $z_1,\ldots,z_k$ we encountered alternatives $(u,u_t,z_t,w,v)$, all passing through the same internal vertex $w$ of $Q$ ({\hypersetup{linkcolor=black}Figure~\ref{fig:shorter}(a)}). No matter how large $k$ is, none of these alternatives preserves $Q$.

What could we have done differently \emph{at the earlier middles}? Consider the shorter segment ending at $w$ in
\[
 P_t=(x,\underbrace{u,u_t,z_t,w}_{\text{length three}},v,y).
\]
Replacing this shorter segment would still leave $w$ on $P_t$. The point is that once we have counted sufficiently many alternatives from $u$ to $w$, we can select a shorter segment on every subsequent occurrence of this configuration. This limits how often $w$ can occur at this position among the alternatives counted for the longer segment.

A replacement for a segment of length $s$ must avoid the $\ell-1$ internal vertices of the partner and the $\ell-s$ vertices of the path outside the segment. Since $(\ell-1)+(\ell-s)<2\ell$, it suffices to find, for each set of at most $2\ell$ vertices other than the segment ends, an alternative avoiding that set.

We process the middles one at a time and record the key of each selected segment. At $z$, let $N_\kappa$ count the earlier middles at which a segment with key $\kappa$ occurred in a selection. We count each middle once, whether $\kappa$ was the key of the entire selection or of a shorter segment. At the end of the pass $N_\kappa$ counts all such middles.

Whenever we inspect a pair of kept arms forming a path with large ends, we choose a shortest segment whose key $\kappa$ of length $s$ satisfies $N_\kappa\ge (4\ell^2)^{s-1}$, or the entire path if no such segment exists. The implementation below also handles pairs of arms that intersect again after the middle.

\begin{samepage}\tolerance=9999\emergencystretch=3em
In {\hypersetup{linkcolor=black}Figure~\ref{fig:shorter}}, the key $(1,u,4,w)$ reaches its threshold after $(4\ell^2)^2$ distinct middles have been counted, whereas $(1,u,5,v)$ requires $(4\ell^2)^3$. Each time we count a new middle for the longer key using an alternative through $w$ at position four, we also count it for the shorter key. Once the shorter key reaches its threshold, no selection at a later middle can contain such an alternative. Thus, by the time the longer key reaches its threshold, at most a $1/(4\ell^2)$ fraction of its counted middles can contribute such an alternative. Summing over forbidden vertices and internal positions gives part~(3) below.
\par\end{samepage}

\begin{lemma}\label{lem:sweep}
In a single pass over the middles we can select segments in $O_\ell(\sbnd)$ time plus $O_\ell(1)$ per selection. No selected segment contains a repeated vertex, and the following hold.
\begin{enumerate}
\setlength{\itemsep}{1pt}
\item Every path with large ends and both arms kept in the search contains a segment selected at its middle.
\item If a segment of length $s<\ell$ with key $\kappa$ is selected at $z$, then $N_\kappa\ge (4\ell^2)^{s-1}$ at $z$.
\item Fix a key $\kappa=(i,u,j,v)$ of length $s$. Before any middle or at the end of the pass, choose for each middle counted in $N_\kappa$ one segment with key $\kappa$ contained in a segment selected there. Every set of at most $2\ell$ vertices other than $u,v$ meets fewer than $\tfrac12(4\ell^2)^{s-1}$ of the chosen segments.
\end{enumerate}
Moreover, a key $\kappa$ is selected $O_\ell(1)$ times per middle and $O_\ell(N_\kappa)$ times over the pass. There are $O_\ell(\sbnd+\ct)$ selections in total.
\end{lemma}
\begin{proof}
Fix a middle $z$. Each path kept by Lemma~\ref{lem:search} at depth $j\ge1$ extends one kept at depth $j-1$. These paths form a tree rooted at $z$ with $O_\ell(1)$ nodes per vertex per depth. Treat all nodes at depth $a$ as left leaves, even if they have children, and those at depth $\ell-a$ as right leaves. Each pair of leaves $x,y$ gives a walk through $z$, and every path with both arms kept arises this way. A segment is given by ancestors $p,q$ of $x,y$ (possibly the leaves themselves) and lies on every walk given by leaves below $p,q$.

Given $x$ and $y$, take a shortest segment of their walk which has equal ends, or has a key $\kappa$ of length $s$ with $N_\kappa\ge (4\ell^2)^{s-1}$, or is the whole walk. We discard it if its ends are equal, and select it otherwise. Thus (2) holds. No selected segment contains a repeated vertex. Indeed, since each arm is a path, two occurrences of the same vertex would lie on opposite sides of the middle. They would delimit a shorter segment with equal ends, contrary to our choice.

Process the left leaves in depth-first order. At $x$, while some right leaf $y$ with $d_xd_y\ge\gamma^2$ is visible, apply the rule to $x,y$. For the resulting nodes $p,q$, hide the right leaves below $q$ until we exit the subtree of $p$. This affects only the right side, even if $p=q$. If $y$ is hidden at $x$, their walk already contains a selected segment or a segment with equal ends. The latter is impossible for a simple path. This proves (1). Each selection marks its own key and those of all its subsegments containing the middle in their interior, $O_\ell(1)$ keys in all. After finishing $z$, increment each marked counter once and clear the marks.

The rule returns each pair $p,q$ at most once, since the leaves below $q$ remain hidden while we are below $p$. A discarded pair has equal labels, and a selected pair determines its key. As each vertex labels $O_\ell(1)$ nodes per depth, the discards take linear time in the size of the tree, and each key is selected $O_\ell(1)$ times at $z$. Since each such middle contributes to $N_\kappa$, the key is selected $O_\ell(N_\kappa)$ times in all. Each step takes $O_\ell(1)$ time.\footnote{Each node stores the largest rounded degree of a visible right leaf in its subtree, or zero if none is visible. We keep a separate flag at $q$ while it is hidden. Its reported maximum is then zero, but we maintain its child groups even as descendants become visible again. On exiting the subtree of $p$, we clear the flag at $q$ and update the maxima up to the root. Group children by their maxima and store a bit mask of nonempty positive groups. There are $O(\sqrt m)$ masks since the degrees are powers of four at most $m$. Tabulating their highest set bits lets us update an ancestor chain or find a maximizing leaf in $O_\ell(1)$ time.}

For (3), note that the chosen segments go through distinct middles, so they are distinct. We claim that at most $(4\ell^2)^{s-2}$ of them have a given vertex $w$ at a given position $p$ with $i<p<j$. This is clear if $p=a$, since then $w$ is the middle. Suppose that $p<a$, the case $p>a$ being symmetric. If a chosen segment has $w$ at position $p$, then the selected segment containing it also contains a shorter segment with key $\kappa'=(p,w,j,v)$. At the last such middle, $N_{\kappa'}<(4\ell^2)^{j-p-1}$, since otherwise the rule would have chosen a shorter segment. All earlier such middles contributed to $N_{\kappa'}$, so there are at most $(4\ell^2)^{j-p-1}\le (4\ell^2)^{s-2}$ in all. It follows that a set of at most $2\ell$ vertices other than $u,v$ meets at most $2\ell(s-1)(4\ell^2)^{s-2}<\tfrac12(4\ell^2)^{s-1}$ of the chosen segments.

Finally, recall that $\tau_s(u,v)$ is the minimum number of paths of length $s$ from $u$ to $v$ in $G'$ left after deleting at most $2\ell$ vertices other than $u,v$. Consider a key $\kappa=(i,u,j,v)$ of length $s$ with $N_\kappa\ge (4\ell^2)^{s-1}$ at the end of the pass. By (3), at least $N_\kappa/2$ of the chosen segments survive any such deletion, and so $N_\kappa\le2\tau_s(u,v)$. For fixed $i,j$ the key is determined by $u,v$. Summing over these keys gives $\sum_\kappa N_\kappa\le 2P_s(G')=O_\ell(\sbnd+\ct)$ by Theorem~\ref{thm:path}, since $\ct(G')\le\ct$. Thus these keys are selected $O_\ell(\sbnd+\ct)$ times in total. By (2), every other selected key has length $\ell$ and $N_\kappa<(4\ell^2)^{\ell-1}$, and its ends form one of the $O_\ell(\sbnd)$ large pairs by~\eqref{eq:g}. Hence there are $O_\ell(\sbnd+\ct)$ selections.
\end{proof}

\subsubsection{Two passes over the middle vertices}\label{sec:passes}
Returning to the example with $\ell=4$, suppose that we select the entire path $(x,u,z_1,v,y)$. How can we tell whether to record $(x,y)$ at $(u,v)$ if we have yet to process the middle of its partner? In the first pass we collect possible partners without asking whether they themselves have partners. In the second pass we use these lists to recognize live paths even when the middle of a partner comes later in the order.

\begin{proof}[Lemma~\ref{lem:large}]
Let $P$ be an $\ell$-edge path between a large pair $(x,y)$ with both arms kept at its middle $z$, and let $S$ consist of at most $\ell$ vertices outside $P$. By Lemma~\ref{lem:sweep}(1), $P$ contains a segment $\sigma$ selected at $z$. We claim that if $\sigma\ne P$, we can replace it by a segment with the same key through an earlier middle while still avoiding $S$.

Indeed, let $\kappa=(i,u,j,v)$ be the key of $\sigma$ and $s=j-i<\ell$. By Lemma~\ref{lem:sweep}(2), $N_\kappa\ge(4\ell^2)^{s-1}$ at $z$. Choose one segment per earlier middle counted in $N_\kappa$ as in Lemma~\ref{lem:sweep}(3). The union of $S$ and the $\ell-s$ vertices of $P$ outside $\sigma$ excludes $u,v$ and has size at most $2\ell$. It meets fewer than $\tfrac12(4\ell^2)^{s-1}\le N_\kappa/2$ chosen segments. Any of the others gives the desired replacement.

In the first pass, for each large pair $(x,y)$ we keep a sublist of $O_\ell(1)$ paths from $x$ to $y$ selected in their entirety. As in Lemma~\ref{lem:lists}, we prepend each new path and reduce the sublist in $O_\ell(1)$ time. We claim that for any $S$ of size at most $\ell$, if some $\ell$-edge path from $x$ to $y$ avoids $S$, then so does one in the final sublist. Choose the earliest such middle $z$. By Lemma~\ref{lem:join}(1) we may take both arms among those kept at $z$. Our claim rules out a shorter selection by minimality of $z$. Thus an entire path avoiding $S$ was selected, and Lemma~\ref{lem:lists} preserves one.

In the second pass we apply Lemma~\ref{lem:sweep} again with new counters and the middles in any order. For each key $\kappa$ of length less than $\ell$ we keep an initially empty set $R_\kappa$ of large pairs. At $z$ form the set $M_z$ by marking the ordered ends of each path selected in its entirety and all pairs in $R_\kappa$ for each shorter segment selected with key $\kappa$. Finish marking before testing any pair, so each $R_\kappa$ contributes only pairs recorded before $z$.

For $(x,y)\in M_z$, join the arms at $z$ by Lemma~\ref{lem:join}(3) with $U=\{z\}$ to list paths from $x$ to $y$ with middle $z$ avoiding any given set of at most $\ell$ vertices. A missing arm or $z\in\{x,y\}$ gives no path. Using the sublist from the first pass, Lemma~\ref{lem:join}(2) with $U=\{x,y\}$ and $S=\varnothing$ now lists exactly the live paths with these ends and middle in $O_\ell(1)$ time plus $O_\ell(1)$ per path. For each such $P$, add its edges to $G_x$ and record $(x,y)$ in $R_\kappa$ for each key of $P$ of length less than $\ell$.

Suppose we miss a live path and choose one from $x$ to $y$ with the earliest such middle $z$. Let $S$ be the interior of a partner $Q$. By Lemma~\ref{lem:join}(1), a path $P$ with these ends and middle and both arms kept at $z$ avoids $S$. Let $\sigma$ be the segment on $P$ selected by Lemma~\ref{lem:sweep}(1). If $\sigma=P$, then $(x,y)\in M_z$. Otherwise our first claim gives an earlier path $P'$ with the same partner $Q$ and a segment with the key $\kappa$ of $\sigma$. By minimality we found $P'$ earlier, so $(x,y)\in R_\kappa$ upon reaching $z$, and again $(x,y)\in M_z$. In either case we find all live paths with these ends and middle, a contradiction.

By Lemma~\ref{lem:sweep}, each pass takes $O_\ell(\sbnd+\ct)$ time apart from our processing of the selections. We test each pair in $M_z$ once, so each of the at most $4\ell \ct$ live paths is found once, at its middle. Thus $\sum_x e(G_x)\le4\ell^2 \ct$ and the lists for $R_\kappa$ receive $O_\ell(\ct)$ insertions. Remove repetitions on each scan of $R_\kappa$, charging each removal to an insertion. To build the adjacency lists of the $G_x$, collect the triples $(x,u,v)$ for both orientations of each edge added to $G_x$. One radix sort of all these triples lets us remove duplicates and form the lists in $O_\ell(m+\ct)$ time.

Marking the ends of selected $\ell$-edge paths costs $O_\ell(\sbnd+\ct)$ in total. For each selected key $\kappa$ of length $s<\ell$, take the final values of $N_\kappa,R_\kappa$. By Lemma~\ref{lem:sweep}, $N_\kappa\ge(4\ell^2)^{s-1}$ and $R_\kappa$ is scanned $O_\ell(N_\kappa)$ times. To bound all scans, including repeated marks, it suffices to show $\sum_\kappa N_\kappa|R_\kappa|=O_\ell(\ct)$ over these keys.

Fix such a key $\kappa=(i,u,j,v)$ and $(x,y)\in R_\kappa$. Some live path $P$ from $x$ to $y$ with partner $Q$ contains a segment $\sigma$ with key $\kappa$. Forbid the $\ell-1$ internal vertices of $Q$ and the $\ell-s$ vertices of $P$ outside $\sigma$. By Lemma~\ref{lem:sweep}(3), these fewer than $2\ell$ vertices meet fewer than $\tfrac12(4\ell^2)^{s-1}\le N_\kappa/2$ of the chosen segments. Substitution gives at least $N_\kappa/2$ live paths with partner $Q$, distinct since their middles differ. For fixed $i,j$ each resulting path determines both $\kappa$ and $(x,y)$, so the sum of $N_\kappa|R_\kappa|/2$ is at most $4\ell \ct$. Summing over $i,j$ proves the bound.
\end{proof}

\section{Constant delay}\label{sec:delay}
To prove Theorem~\ref{thm:delay}, we first reduce enumeration to reporting. While printing one batch of cycles, we use the following lemma to find the next.

\begin{lemma}\label{lem:delayquota}
Let $G$ be as in Theorem~\ref{thm:delay}. For every integer $q\ge1$ we can deterministically find $\min\{q,\ct\}$ distinct copies of $C_{2\ell}$ in $G$ in $O_\ell(\min\{n^2,\sbnd\}+q)$ time.
\end{lemma}

\begin{proof}[Theorem~\ref{thm:delay}]
Start with $q=\lceil\min\{n^2,\sbnd\}\rceil$ and apply Lemma~\ref{lem:delayquota} during preprocessing. If we obtain fewer than $q$ cycles, we have all of them. Print them and stop.

Otherwise we have a list of $q$ distinct cycles, at most $q/2$ of which have been printed. While printing \emph{all} remaining entries through position $q$, request up to $2q$ cycles by Lemma~\ref{lem:delayquota}. Radix-sort a copy of the list together with the answers by the lexicographically least traversal of each cycle, marking the origin of each entry. If the request returns $2q$ cycles, at least $q$ are new. Append exactly $q$ of them. Otherwise append all missing cycles. In both cases the original list stays in order.

Since $G$ is connected, $q\ge m\ge n-1$. The request and sorting take $O_\ell(q)$ time. At least $q/2$ entries remain to be printed at the start of the stage, so a constant number of steps before each print suffices. If the list now has $2q$ entries, exactly $q$ have been printed and we continue with $2q$ in place of $q$. Otherwise we print the rest and stop. This gives $O_\ell(1)$ delay including termination, and $O_\ell(\min\{n^2,\sbnd\}+\ct)$ total time.
\end{proof}

\subsection{Proof of Lemma~\ref{lem:delayquota}}\label{sec:sharper}
The subgraphs used in the proof need not be connected. After discarding isolated vertices we still have $n\le2m$, which suffices for the searches and joins of Section~\ref{sec:cover}. As in that section, we compute the rounded degrees, marks and sets $R_j$ in the graph $G'$ left after deleting vertices of degree greater than $\gamma^2$ and discarding isolated vertices. The parameters $m$ and $\ct$ refer to $G$.

We first sharpen the bounds on the searches from marked vertices and the first pass over the middles. These are the only two parts of the preparation whose bounds depend on $\ct$.

\begin{lemma}\label{lem:sharper}
For every $\rho\ge1$ and $1\le j<\ell$ we have
\[
          \sum_{(r,z)\in R_j} \min\{d_z,d_r^{\,\ell-j}\}
            =O_\ell\!\left(\rho\,\sbnd+\frac{\ct}{\rho}\right).
\]
\end{lemma}
\begin{proof}
Recall that $(r,z)\in R_j$ if $r$ is marked, $d_r\ge\gamma$ and $G^{(d_r)}$ contains a $j$-edge path from $r$ to $z$. The sum bounds the cost of scanning the neighbors of $z$ for $j\le\ell-2$ and the shorter of the adjacency lists of $r,z$ for $j=\ell-1$, up to a constant factor.

Lemma~\ref{lem:scan} is the case $\rho=1$. We follow its proof in Section~\ref{sec:scan} with one change. We multiply the threshold for heavy suffixes by $\rho$. By~\eqref{eq:g} the light full extensions now have total weight $O_\ell(\rho\,\sbnd)$. Suppose the heavy extensions carry at least half the total weight $W$ of all extensions. The ratio of successive thresholds is still $64\ell^4$, so the same argument for avoiding forbidden vertices applies.

When we choose $r_k$, the class has weight at least $\rho(64\ell^4)^{e-1}g(z,y_{k-1})^2$, where $e$ is the chosen suffix length. We retain at least a $1/(32\ell^2)$ fraction after exclusions. Thus the factors sum to at least $\rho/(32\ell^2)$ after division by $g(z,y_{k-1})^2$. This gain applies to the final return, even when $e=\ell$. Since $\rho\ge1$, the constructions have total weight $\Omega_\ell(\rho W)$. The weight of each construction is still given by~\eqref{eq:cycleweight}. Summing over $z$ using~\eqref{eq:tel} as in Section~\ref{sec:scan} again gives $O_\ell(1)$ per cycle. Hence $W=O_\ell(\ct/\rho)$ in this case and $W=O_\ell(\rho\,\sbnd)$ otherwise. As in Section~\ref{sec:scan}, the sum in the statement is at most $W/(64\ell^4)$.
\end{proof}

\begin{lemma}\label{lem:selections}
The algorithm of Lemma~\ref{lem:sweep} selects $O_\ell\bigl(\sbnd(1+\ct/\sbnd)^{1-2^{1-\ell}}\bigr)$ segments per pass over the middle vertices.
\end{lemma}
\begin{proof}
For $2\le s\le\ell$, let $a_s$ count selections of length $s$ and $k_s$ their distinct keys. We first show that for any $0<p\le1$,
\[
                  p^s a_s=O_\ell(\sbnd+p^{2\ell}\ct+k_s).
\]
Fix positions $i<j$ with $j-i=s$. For each selected key $\kappa=(i,u,j,v)$ choose one segment through each of the $N_\kappa$ middles counted at the end of the pass, as in Lemma~\ref{lem:sweep}(3). For the analysis only, form a random graph $H$ on $V(G')$ by keeping each edge of $G'$ independently with probability $p$. Then $e(H)\le m$, $\Delta(H)\le\gamma^2\le m^{2/(\ell+1)}$ and $\mathbb E[\ct(H)]=p^{2\ell}\ct(G')\le p^{2\ell}\ct$.

Here $\tau_s(u,v)$ is the minimum number of $s$-edge paths from $u$ to $v$ left in $H$ after deleting at most $2\ell$ vertices other than $u,v$. Each chosen segment survives the sampling with probability $p^s$. By Lemma~\ref{lem:sweep}(3), any such deletion destroys fewer than $\tfrac12(4\ell^2)^{s-1}$ surviving segments for this key, even if we choose the vertices after seeing $H$. Thus
\[
          \mathbb E[\tau_s(u,v)]\ge p^sN_\kappa-\tfrac12(4\ell^2)^{s-1}.
\]
For fixed $i,j$ each ordered pair $(u,v)$ determines at most one selected key. Summing over these keys and applying Theorem~\ref{thm:path} with $t=s$ to each realization of $H$ gives
\[
\begin{aligned}
 p^s\sum_\kappa N_\kappa
 &\le \mathbb E\!\left[\sum_{u\ne v}\tau_s(u,v)\right]+O_\ell(k_s) = \mathbb E[P_s(H)]+O_\ell(k_s)\\
 &=O_\ell\!\left(\sbnd+\mathbb E[\ct(H)]+k_s\right)
  = O_\ell\!\left(\sbnd+p^{2\ell}\ct+k_s\right).
\end{aligned}
\]
Here we used linearity of expectation and added at most $\tfrac12(4\ell^2)^{s-1}$ for each of at most $k_s$ keys. Each key is selected $O_\ell(N_\kappa)$ times by Lemma~\ref{lem:sweep}, so summing over the $O_\ell(1)$ choices of $i,j$ proves the claim.

We now show by downward induction on $s$ that
\[
 k_s=O_\ell\!\left(\sbnd(1+\ct/\sbnd)^{1-2^{s-\ell}}\right),\qquad
 a_s=O_\ell\!\left(\sbnd(1+\ct/\sbnd)^{1-2^{s-1-\ell}}\right).
\]
For $s=\ell$ the ends form a large pair, so $k_\ell=O_\ell(\sbnd)$ by~\eqref{eq:g}. For $s<\ell$, at the first selection of a key $\kappa$ of length $s$, Lemma~\ref{lem:sweep}(2) gives $N_\kappa\ge(4\ell^2)^{s-1}$. Thus an earlier selection contained a segment with key $\kappa$ and was longer than $s$. Each selection contains only $O_\ell(1)$ segments, so $k_s=O_\ell(a_{s+1}+\cdots+a_\ell)$, giving the first bound by induction.

At each length choose $p^{2\ell}=(1+\ct/\sbnd)^{-2^{s-\ell}}$. Then $p^{2\ell}\ct$ is at most $\sbnd(1+\ct/\sbnd)^{1-2^{s-\ell}}$. The claim gives the second bound since $p^{-s}\le p^{-\ell}=(1+\ct/\sbnd)^{2^{s-1-\ell}}$. Summing over $s\ge2$ proves the lemma.
\end{proof}

\begin{lemma}\label{lem:prepare}
Let $G$ be a graph without isolated vertices. There is a deterministic reporting algorithm with preparation time
\[
          O_\ell\!\left(\sbnd\bigl(1+\ct/\sbnd\bigr)^{1-2^{1-\ell}}\right).
\]
If preparation takes $t$ steps, then for any integer $q\ge1$ we can retrieve $\min\{q,\ct\}$ distinct cycles in $O_\ell(t+q)$ time. Neither procedure needs to know $\ct$.
\end{lemma}
\begin{proof}
Scan the input, search from vertices of degree above $\gamma^2$ as in Section~\ref{sec:cover}, list the cheap paths and search from marked vertices as in Lemma~\ref{lem:sources}. For each join in Lemmas~\ref{lem:through} and~\ref{lem:sources} record pointers to the prepared lists or search states of the two families. For large pairs perform only the first pass of Section~\ref{sec:passes}, storing the search states, the selections in order at each middle and the final sublists of entire paths.

By Lemma~\ref{lem:sharper} with $\rho=(1+\ct/\sbnd)^{1/2}$ the searches from marked vertices take $O_\ell(\sbnd(1+\ct/\sbnd)^{1/2})$ time. This choice of $\rho$ is only for the analysis. The other steps take $O_\ell(\sbnd)$ time plus constant time per selection by Lemmas~\ref{lem:cheap} and~\ref{lem:sweep}. Lemma~\ref{lem:selections} gives the bound since $1-2^{1-\ell}\ge1/2$.

Given $q$, replay the selections in order for the second pass of Section~\ref{sec:passes}. They are independent of the remembered pairs. At each middle finish marking before testing any pair, test each pair once and save each live path with its first partner in the sublist for its ordered ends. By parts (2) and (3) of Lemma~\ref{lem:join}, we may stop during a test. The tests take constant time per pair tested plus $O_\ell(1)$ per live path found.

Stop at $4\ell q$ distinct live paths. Together with their partners these give at least $q$ distinct cycles, since each cycle admits only $4\ell$ starts and directions. Otherwise we have all live paths. Group them by ordered ends, prepare each group by Lemma~\ref{lem:lists} and record its join with itself. These joins cover case 1 of Lemma~\ref{lem:cover}.

In the latter case execute the recorded joins until exhausted or until they produce $10\ell q$ pairs. We count these pairs before the final check in {\hypersetup{linkcolor=black}case 3 of Lemma~\ref{lem:sources}} and before removing duplicates, since each pair already determines a cycle. A cycle through a deleted vertex occurs twice at the first such vertex. Each remaining cycle occurs at most $4\ell$ times from live paths, $2\ell$ times from cheap halves oriented from the smaller end, and $4\ell$ times from marked vertices, once per start and direction by Lemma~\ref{lem:sources}. Thus we have at least $q$ distinct cycles or all cycles. In either branch radix-sort the lexicographically least traversals, remove repetitions and return the first $q$ distinct cycles or all if fewer.

{\hypersetup{linkcolor=black}By Lemma~\ref{lem:join}(3)}, executing $J$ joins up to a total of $p$ reported pairs takes $O_\ell(J+p)$ time, even if we stop partway through the last join. Since we recorded $O_\ell(t)$ joins during preparation and added fewer than $4\ell q$ during retrieval, $J=O_\ell(t+q)$. As $p\le 10\ell q$, the joins take $O_\ell(t+q)$ time in total. Grouping and sorting take $O_\ell(m+q)$ time, and preparation included an input scan.

It remains to bound the second pass up to any stopping point. Let $r$ count the live paths found so far. Replaying selections and marking ends of entire paths takes constant time per stored selection. As in Section~\ref{sec:passes}, we charge removal of duplicate entries to the $O_\ell(r)$ insertions. We need only bound the entries scanned in the lists $R_\kappa$, including repeated marks.

Take $N_\kappa,R_\kappa$ just before the current middle $z$, or at the end if the pass is complete. For each scanned key of length $s<\ell$, Lemma~\ref{lem:sweep} gives $N_\kappa\ge(4\ell^2)^{s-1}$ and $O_\ell(1)$ selections of this key per middle. Each earlier middle selecting it contributed to $N_\kappa$, so even including $z$ there are $O_\ell(N_\kappa)$ scans, all using pairs in this $R_\kappa$ since marking precedes testing.

For each $(x,y)\in R_\kappa$, fix an earlier live path with these ends containing a segment with key $\kappa$. As in Section~\ref{sec:passes}, part~(3) of Lemma~\ref{lem:sweep} gives at least $N_\kappa/2$ replacements through distinct earlier middles preserving its partner. All these live paths have already been found. For fixed positions each determines $\kappa$ and $(x,y)$, so $\sum_\kappa N_\kappa|R_\kappa|=O_\ell(r)$ over scanned keys. Since $r\le4\ell q$, this proves the retrieval bound.
\end{proof}

\begin{proof}[Lemma~\ref{lem:delayquota}]
We first show that $O_\ell(\sbnd+q)$ time suffices at every density. We may cap $q$ at $n^{2\ell}$. By Lemma~\ref{lem:prepare}, for a graph with $e$ edges, no isolated vertices and at most $q$ cycles, the preparation time is bounded by a constant depending only on $\ell$ times
\begin{equation}\label{eq:prepbudget}
 e^{2\ell/(\ell+1)}(1+q/e^{2\ell/(\ell+1)})^{1-2^{1-\ell}}
 =\bigl(e^{2\ell/(\ell+1)}\bigr)^{2^{1-\ell}}
  \bigl(e^{2\ell/(\ell+1)}+q\bigr)^{1-2^{1-\ell}}.
\end{equation}
Solve graphs with at most $2\ell$ edges directly. Otherwise split the edges into $2\ell+1$ parts of sizes differing by at most one. Delete each part in turn and discard isolated vertices. Every $2\ell$-cycle survives at least one of these deletions. Renumber the vertices locally, restoring their original names before combining or returning any lists. Run the preparation of Lemma~\ref{lem:prepare} on each subgraph with the above time limit, using its own edge count and rounding up within a constant factor using powers of two.

If a preparation exceeds its budget, its subgraph has more than $q$ cycles. Continue with that subgraph alone before retrieving anything. Otherwise request up to $q$ cycles per subgraph. Return any list of size $q$. If none has size $q$, all lists are complete and every cycle occurs in their union since it misses at least one part. Radix-sort the least traversals, remove repetitions and return the first $q$ distinct cycles or all if fewer. After a descent the current graph has more than $q$ cycles, so this also answers the original request.

Each deletion removes at least a $1/(4\ell+2)$ fraction of the edges. Thus after $k$ descents there are at most $(1-1/(4\ell+2))^km$ edges. We split just one graph at each depth. On the right of~\eqref{eq:prepbudget} the first factor is bounded by a geometrically decreasing sequence and the second is at most $(\sbnd+q)^{1-2^{1-\ell}}$. The budgets therefore sum to
\[
  O_\ell\Bigl((\sbnd)^{2^{1-\ell}}(\sbnd+q)^{1-2^{1-\ell}}\Bigr)=O_\ell(\sbnd+q).
\]
Construction and renumbering take linear time per level in its edge count. Computing the budgets from bit lengths takes $O_\ell(\log^2(2+m))$ time in all. We retrieve only at the last level. By Lemma~\ref{lem:prepare} the actual preparation times pay for retrieval apart from $O_\ell(q)$ time, so the final retrieval and sorting fit the same bound.

This suffices when $\sbnd\le n^2$. Otherwise keep any $\min\{m,\lceil K_\ell n(n^2+q)^{1/(2\ell)}\rceil\}$ edges and discard isolated vertices. If edges were deleted, $(n^2+q)^{1/(2\ell)}\ge n^{1/\ell}$ ensures that~\eqref{eq:dense} gives at least $q$ cycles for sufficiently large $K_\ell$. Rounding up to a power of two before taking the minimum is harmless. Applying the preceding algorithm takes $O_\ell(n^2+q)$ time including the input scan, since
\[
     \bigl(n(n^2+q)^{1/(2\ell)}\bigr)^{2\ell/(\ell+1)}=n^{2\ell/(\ell+1)}(n^2+q)^{1/(\ell+1)}\le n^2+q.\qedhere
\]
\end{proof}

\section{A Tur\'an-type bound for paths}\label{sec:appendix}
Let $G$ have at most $m$ edges and maximum degree at most $m^{2/(\ell+1)}$. For $2\le t\le\ell$, let $\tau_t(x,y)$ be the minimum number of $t$-edge paths from $x$ to $y$ left after deleting at most $2\ell$ other vertices. To prove Theorem~\ref{thm:path} we must show that
\[
            P_t(G)=\sum_{x\ne y}\tau_t(x,y)=O_\ell(\sbnd+\ct).
\]
We may assume that $G$ has an edge. Increasing the upper bound $m$ to $\max\{m,\ct^{(\ell+1)/(2\ell)}\}$ preserves both hypotheses on $G$ and replaces $\sbnd$ by $\max\{\sbnd,\ct\}$. Thus we may assume throughout this section that $m\ge1$ and $\ct\le\sbnd$.

If $x$ and $y$ are joined by a path of length $2\ell-t$, at least $\tau_t(x,y)$ paths close $2\ell$-cycles with it. The difficulty is to handle pairs with no such path.

We say that an edge $(u,v)$ is \emph{flexible} if for every set $S$ of at most $2\ell$ vertices other than $u,v$, there is a three-edge path from $u$ to $v$ which avoids $S$. Replacing a flexible edge by such a path adds two edges, so a $t$-edge path with $\ell-t$ flexible edges can be turned into a path of length $2\ell-t$, and hence the paths that remain to be counted have few flexible edges.

We assign cost two to every flexible edge and cost one to every other edge. The \emph{cost} of a walk is the sum of the costs of its edges, counted with multiplicity. Thus a walk of length $t$ that traverses a flexible edge on $k$ of its steps has cost $t+k$.

The following lemma bounds the number of edges of cost one. For vertex sets $A,A'$ let $e_1(A,A')$ count the ordered pairs $(u,v)\in A\times A'$ such that $(u,v)$ is an edge of $G$ which is not flexible.

\begin{lemma}\label{lem:product}
Let $\ell\ge3$ and let $G$ be a graph with at most $m$ edges, maximum degree at most $m^{2/(\ell+1)}$ and at most $\sbnd$ copies of $C_{2\ell}$. For every two sets of vertices $A,A'$ of $G$, not necessarily disjoint, we have
\[
              e_1(A,A')=O_\ell\bigl(m^{1/\ell}\sqrt{|A||A'|}\bigr).
\]
\end{lemma}

\begin{proof}[Theorem~\ref{thm:path}]
Consider first the pairs $(x,y)$ for which there is a path of length $2\ell-t$ from $x$ to $y$, and fix one such path for each of them. If we delete its $2\ell-t-1$ internal vertices, then at least $\tau_t(x,y)$ paths of length $t$ from $x$ to $y$ survive, and each of them forms a $2\ell$-cycle with the fixed path. The cycle, the vertex $x$ and the direction determine $y$ and the $t$-edge path, so these pairs contribute at most $4\ell \ct$ to the sum. If $t=\ell$ then this covers all pairs with $\tau_t(x,y)>0$, so from now on we assume that $t<\ell$.

Fix $x$, and let $Y_x$ be the set of vertices $y\ne x$ for which there is no path of length $2\ell-t$ from $x$ to $y$. We claim that a $t$-edge path from $x$ to a vertex of $Y_x$ has at most $\ell-t-1$ flexible edges. Otherwise, we replace $\ell-t$ of its flexible edges, one after the other, by three-edge paths which avoid all other vertices of the current path. This is possible since the current path always has at most $2\ell$ vertices, and it gives a path of length $t+2(\ell-t)=2\ell-t$ with the same ends, a contradiction. Hence every such path costs at most $t+(\ell-t-1)=\ell-1$.

We now choose $\tau_t(x,y)$ paths for every $y\in Y_x$, and encode them by walks of cost at most $\ell-2$.

Suppose first that $y$ has a neighbor $w\ne x$ which is also a neighbor of some $y'\in Y_x$ with $y'\ne y$. In this case we choose $\tau_t(x,y)$ paths of length $t$ from $x$ to $y$ which avoid $w$ and $y'$. If such a path has cost at least $\ell-1$, it has at least $\ell-t-1$ flexible edges. Append $(y,w)$ and $(w,y')$ and replace $\ell-t-1$ flexible edges of the original path as above. This gives a path of length $t+2+2(\ell-t-1)=2\ell-t$ from $x$ to $y'$, a contradiction. Thus each selected path costs at most $\ell-2$. When $t=\ell-1$, the two appended edges alone give the contradiction, so $\tau_t(x,y)=0$ in this case.

Suppose now that $y$ has no such neighbor. Then we choose any $\tau_t(x,y)$ paths of length $t$ from $x$ to $y$ and omit the last edge of each of them, which leaves a walk of cost at most $\ell-2$. The last vertex $w\ne x$ of this walk has no neighbor in $Y_x$ other than $y$, so the walk determines the path. Since the walk determines $x$ and the two types have $t$ and $t-1$ edges, respectively, we conclude that $\sum_x\sum_{y\in Y_x}\tau_t(x,y)$ is at most the number of walks of cost at most $\ell-2$ in $G$.

It remains to count these walks. We may assume that $G$ has no isolated vertices, and so it has at most $2m$ vertices. We claim that for every $0\le q\le\ell-2$ and every set of vertices $A$, the number of walks of cost $q$ which end in $A$ is
\begin{equation}\label{eq:walks}
              O_\ell\bigl(\sqrt{m|A|}\,(m^{1/\ell}\log(2m))^q\bigr).
\end{equation}
For $q=0$ this holds since $|A|\le\sqrt{2m|A|}$. For $q\ge1$ we consider separately the walks whose last edge has cost $i$, for $1\le i\le\min\{2,q\}$. For $k\ge1$ let $A_k$ be the set of vertices which have at least $k$ neighbors in $A$ through edges of cost $i$. A walk of cost $q-i$ which ends at a vertex $v$ can be continued to $A$ in as many ways as there are values of $k$ with $v\in A_k$. Hence the number of walks that we consider is the sum over $k$ of the number of walks of cost $q-i$ which end in $A_k$.

The number of ordered pairs in $A_k\times A$ joined by an edge of cost $i$ is at least $k|A_k|$ and at most $O_\ell(m^{i/\ell}\sqrt{|A_k||A|})$. Indeed, for $i=1$ this is Lemma~\ref{lem:product}, and for $i=2$ the degree bound gives at most $m^{2/(\ell+1)}\min\{|A_k|,|A|\}\le m^{2/\ell}\sqrt{|A_k||A|}$ such pairs. Therefore $\sqrt{|A_k|}=O_\ell(m^{i/\ell}\sqrt{|A|}/k)$. By induction, the number of walks that we consider is at most
\[
  \sum_{1\le k\le m}O_\ell\Bigl(\sqrt m\,(m^{1/\ell}\log(2m))^{q-i}\cdot\frac{m^{i/\ell}\sqrt{|A|}}k\Bigr)
     =O_\ell\bigl(\sqrt{m|A|}\,(m^{1/\ell}\log(2m))^q\bigr),
\]
since $\sum_{1\le k\le m}1/k=O(\log(2m))$ and $i\ge1$. This proves~\eqref{eq:walks}.

Taking $A=V(G)$ in~\eqref{eq:walks} and summing over $0\le q\le\ell-2$ gives $O_\ell(m^{1+(\ell-2)/\ell}(\log(2m))^{\ell-2})=O_\ell(\sbnd)$ walks, since $\frac{2\ell}{\ell+1}-(1+\frac{\ell-2}{\ell})=\frac{2}{\ell(\ell+1)}>0$. Returning to the original value of $m$ and combining the bounds for the two sets of pairs, we obtain
\begin{align*}
 P_t(G)
  &= \sum_x\sum_{y\notin Y_x\cup\{x\}}\tau_t(x,y)
     +\sum_x\sum_{y\in Y_x}\tau_t(x,y)\\
  &\le 4\ell\,\ct(G)+O_\ell\bigl(\max\{\sbnd,\ct(G)\}\bigr)\\
  &= O_\ell\bigl(\sbnd+\ct(G)\bigr).\qedhere
\end{align*}
\end{proof}

\subsection{Proof of Lemma~\ref{lem:product}}\label{sec:product}
In this proof a \emph{segment} is any contiguous part of a walk, including a prefix or a suffix. We construct cycles as in Section~\ref{sec:scan}. The bipartite graph we use may have very different minimum degrees $a\ge b$. Replacing two edges at a time gives $\Omega_\ell(ab)$ choices for the two forward steps from either side, whereas a single step may give only $b$.

\begin{proof}[Lemma~\ref{lem:product}]
Let $C$ be a sufficiently large constant depending only on $\ell$, and suppose that $e_1(A,A')\ge C\,m^{1/\ell}\sqrt{|A||A'|}$ for some nonempty $A,A'$. Color every vertex red or blue at random. A pair counted by $e_1(A,A')$ goes from red to blue with probability $1/4$, so for some coloring we get a bipartite graph between the red vertices of $A$ and the blue vertices of $A'$ with at least $e_1(A,A')/4$ edges, none of which is flexible in $G$. Repeatedly delete a vertex on the red side of current degree less than $e_1(A,A')/(16|A|)$ or one on the blue side of current degree less than $e_1(A,A')/(16|A'|)$, until neither is possible. We delete at most $e_1(A,A')/8$ edges, so the remaining graph $G'$ is not empty. Let $a\ge b$ be the minimum degrees on its two sides. Then $ab\ge e_1(A,A')^2/(256|A||A'|)$, and since $a\le m^{2/(\ell+1)}\le m^{2/\ell}$, we have
\begin{equation}\label{eq:ab}
        ab\ \ge\ (C/16)^2m^{2/\ell},\qquad b\ \ge\ (C/16)^2 .
\end{equation}

For a vertex $v$ of $G'$ let $\delta(v)\in\{a,b\}$ be the minimum degree on its side. For a walk $(v_0,\ldots,v_s)$ in $G'$ with $s\ge1$ we define its weight to be
\[
                      \prod_{j=1}^{s-1}\frac{\delta(v_j)}{\deg_{G'}(v_j)}.
\]
Thus every weight is at most one, and a single edge has weight one. Extending a walk at either end $v$ gives $\deg_{G'}(v)$ choices, each multiplying its weight by $\delta(v)/\deg_{G'}(v)$. Thus the total weight is multiplied by exactly $\delta(v)$, and each choice accounts for a $1/\deg_{G'}(v)\le1/b$ fraction of it. In particular, the total weight of the walks with $s$ edges which start on a given side is $|E(G')|$ times the product of $\delta$ over the $s-1$ internal positions.

Let $T$ be such that $T^{\ell-1}=(ab)^{(\ell+1)/2}/(4|E(G')|)$. With this choice of $T$, we will show that among the $\ell$-edge walks starting on the side of minimum degree $a$, the heavy walks defined below carry at least three quarters of the total weight. For $s\ge2$, we say that a walk with $s$ edges from $x$ to $y$ is \emph{heavy} if all walks with $s$ edges from $x$ to $y$ in $G'$ have total weight at least $T^{s-1}$. By~\eqref{eq:ab} and $|E(G')|\le m$ we have $T^{\ell-1}\ge(C/16)^{\ell+1}m^{1/\ell}/4$, so we may assume that $T$ and $b$ are both at least $64\ell^4$.

Consider the walks with $\ell$ edges which start on the side of minimum degree $a$, and let $\delta_0,\ldots,\delta_\ell$ be the values of $\delta$ at their positions. There are at most $|E(G')|/\delta_0$ options for the first vertex and $|E(G')|/\delta_\ell$ for the last one, so the walks which are not heavy have total weight at most $|E(G')|^2T^{\ell-1}/(\delta_0\delta_\ell)$. The total weight of all $\ell$-edge walks starting on this side is $|E(G')|\delta_1\cdots\delta_{\ell-1}$. Since $\delta_0=a\ge b$, we have $\delta_0\cdots\delta_\ell\ge(ab)^{(\ell+1)/2}$, so the walks which are not heavy have at most a $1/4$ fraction of the total weight.

For every edge $(u,v)$ of $G'$, fix a set $S_{u,v}$ of at most $2\ell$ vertices other than $u,v$ which meets every three-edge path from $u$ to $v$ in $G$. Such a set exists since $(u,v)$ is not flexible. We say that a walk is good if it is a path, and $w\notin S_{u,v}$ for every three consecutive vertices $u,v,w$ on it. When we construct a walk with $\ell$ edges step by step, this forbids at most $3\ell$ vertices in each step. All choices for the next vertex have the same total weight of completions, since each later extension multiplies the total weight by a factor depending only on the side. Hence the walks which are not good have at most a $3\ell^2/b\le1/4$ fraction of the total weight.

We claim that no segment $(u,v,w)$ of a good walk is heavy. Indeed, if $v'\ne v$ is another common neighbor of $u$ and $w$ in $G'$, then $(u,v',w,v)$ is a three-edge path from $u$ to $v$. Since $w\notin S_{u,v}$, we have $v'\in S_{u,v}$. Thus there are at most $2\ell+1<T$ walks with two edges from $u$ to $w$.

At least half the weight is therefore on good heavy paths. Choose a shortest heavy segment of each, breaking ties arbitrarily. Among at most $\ell^2$ possible intervals, some $[i,i+e]$ with $e\ge3$ is chosen for paths carrying at least a $1/(2\ell^2)$ fraction of the total weight.

Let $\Omega$ consist of all $e$-edge walks starting on the side of position $i$, and let $\mathcal A$ consist of the heavy paths in $\Omega$ with no shorter heavy segment. Extending each walk by $i$ edges on the left and $\ell-i-e$ on the right multiplies its weight by the same factor when summed over all extensions. Hence $\mathcal A$ has at least a $1/(2\ell^2)$ fraction of the weight of $\Omega$. Apply Lemma~\ref{lem:keep} with $\eta=1/(16\ell^2)$ to the partitions by the two ends, by the first $e-1$ edges and by the first $e-2$ edges. Let $\mathcal F\subseteq\mathcal A$ be the resulting family.

As in Section~\ref{sec:scan}, consider a class meeting $\mathcal F$ and a set of at most $2\ell$ forbidden vertices. For fixed ends we forbid these vertices at the internal positions, and for a fixed prefix we forbid them at all positions after the prefix. We claim that the remaining members of $\mathcal F$ in the class have at least an $\eta/2$ fraction of its weight. Since $2\ell^2/(64\ell^4)=\eta/2$, it suffices to show that the members of $\mathcal F$ in this class having a given vertex $w$ at any one such position account for at most a $1/(64\ell^4)$ fraction of the class weight.

For a fixed prefix, at most one choice of the next edge leads to $w$. This excludes at most a $1/b$ fraction even at the second new position, by conditioning on the first step. For fixed ends $x,y$, the class contains a heavy walk and thus has weight at least $T^{e-1}$. If a member of $\mathcal F$ in this class has $w$ at an internal position $p$, then each of its two parts, from $x$ to $w$ and from $w$ to $y$, is a single edge or is not heavy. The weight of a walk through $w$ at position $p$ is the product of the weights of its two parts times $\delta(w)/\deg_{G'}(w)\le1$. Thus all such walks in the class have total weight at most $T^{p-1}T^{e-p-1}=T^{e-2}$. This proves the claim since $b,T\ge64\ell^4$.

Write $\ell-e$ as a sum of twos and at most one $1$, in a fixed order. Start with a path in $\mathcal F$ from $x$ to $y$. For each term $s$, take another path in $\mathcal F$ from $x$ to the current $y$ and follow its last $s$ edges backwards. Keep its first $e-s$ edges and follow a different ending in $\mathcal F$ forwards to a new end $y$. Finally return to $x$ along a reversed path in $\mathcal F$ from $x$ to $y$. Each required class contains the preceding path. Only the pieces traversed must avoid previously used vertices, except for the return to $x$. This gives a cycle of length $2e+2(\ell-e)=2\ell$.

For each backward move, fix in advance one path for each distinct $s$-edge suffix with given path endpoints $x,y$. Use its prefix for the forward move. Now the cycle, $x$ and the direction determine all choices, so each cycle is counted at most $4\ell$ times.

Since each weight is at most one, we have at least $\eta |E(G')|\prod_{j=i+1}^{i+e-1}\delta_j$ choices for the first path and at least $\frac\eta2T^{e-1}$ for the final return.

When we walk back along $s$ edges, the available paths have total weight at least $\frac\eta2T^{e-1}$. Those with the same last $s$ edges have total weight at most $T^{e-s-1}$. Indeed, the prefix has fixed ends and is either a single edge or a walk which is not heavy, and adding the fixed suffix cannot increase its weight. This leaves at least $\frac\eta2T^s$ choices.

For the forward move, each extension weighs at most as much as the fixed prefix. The whole class weighs $ab$ times as much for $s=2$ and at least $b$ times as much for $s=1$. Keeping at least an $\eta/2$ fraction gives at least $\frac\eta2ab$ and $\frac\eta2b$ choices, respectively.

The powers of $T$ multiply to $T^{(\ell-e)+(e-1)}=T^{\ell-1}$. Each pair of consecutive positions contributes $ab$, and any single remaining position contributes at least $b$. Thus the values of $\delta$ from the first path multiply to at least $(ab)^{(e-1)/2}\sqrt{b/a}$, and those from the forward steps to at least $(ab)^{(\ell-e)/2}\sqrt{b/a}$. As $b/a=ab/a^2\ge ab/m^{4/(\ell+1)}$, the number of $2\ell$-cycles is, up to a positive constant factor depending on $\ell$, at least
\[
   |E(G')|\,T^{\ell-1}(ab)^{(\ell-1)/2}\cdot\frac{ab}{m^{4/(\ell+1)}}
     =\frac{(ab)^{\ell+1}}{4m^{4/(\ell+1)}}
     \ \ge\ \frac{(C/16)^{2\ell+2}}4\,m^{2+\frac2\ell-\frac4{\ell+1}} .
\]
Since $2+\frac2\ell-\frac4{\ell+1}>2-\frac2{\ell+1}=\frac{2\ell}{\ell+1}$, this is larger than $\sbnd$ if $C$ is large enough, contradicting our assumption that $\ct\le\sbnd$.
\end{proof}

\section{A counterexample to unbalanced supersaturation}\label{sec:counter}
\begingroup
\setlength{\abovedisplayskip}{6pt}
\setlength{\belowdisplayskip}{6pt}
To prove Theorem~\ref{thm:counter}, we construct a bipartite graph from a hypergraph in such a way that every $2\ell$-cycle comes from a single hyperedge. We start with the following special case of a result on the Brown--Erd\H{o}s--S\'os problem.

\begin{citedthm}[Shangguan and Tamo~{\cite[Theorem~3, p.~1495]{ST}}]\label{thm:hyper}
For fixed integers $r\ge\ell\ge3$ and all sufficiently large $N$, there is an $r$-uniform hypergraph on $N$ points with
\[
 M=\Omega_{r,\ell}\bigl(N^{\ell/(\ell-1)}(\log N)^{1/(\ell-1)}\bigr)
\]
edges in which any $i$ distinct edges cover at least $i(r-1)+1$ points for every $2\le i\le\ell$.
\end{citedthm}
To obtain this form of their theorem, set $e=\ell$ and $v=\ell r-\ell$. Then $v\ge r+1$ and $\gcd(e-1,er-v)=\gcd(\ell-1,\ell)=1$. The lower bound on the size of the union is $ir-\lceil(i-1)\ell/(\ell-1)\rceil+1=i(r-1)+1$.

\begin{proof}[Theorem~\ref{thm:counter}]
Fix $K>0$ and an integer $r\ge\ell$ with $r>2K$. Take the hypergraph in Theorem~\ref{thm:hyper}. Its union condition confines each cycle to a single complete bipartite graph, while the number of hyperedges determines how far we fall short of the conjectured bound.

Replace each hyperedge by $t$ copies and join each copy to the $r$ points of its original. The resulting bipartite graph $G$ has
\[
       a=N,\qquad b=Mt,\qquad m=rMt .
\]
For each $N$ take $t$ sufficiently large that $a+(ab)^{(\ell+1)/(2\ell)}\le b$. This is possible since $(\ell+1)/(2\ell)<1$. Then the edge condition holds since $r>2K$.

Consider a $2\ell$-cycle and read the hyperedges corresponding to its vertices on the side of size $b$ in cyclic order. If the cycle uses copies of $i\ge2$ distinct hyperedges, it switches between hyperedges at least $i$ times. Each switch occurs at a distinct point shared by two of the hyperedges. The union of the $i$ hyperedges therefore contains at most $ir-i$ points, contrary to Theorem~\ref{thm:hyper} since $i\le\ell$. Thus all copies on the cycle come from one hyperedge.

Each hyperedge contributes at most $r^\ell t^\ell$ cycles in its $K_{r,t}$. Both this bound and the conjectured lower bound grow as $t^\ell$, so increasing $t$ to meet the edge condition costs nothing in the comparison. What matters is that $M$ exceeds $N^{\ell/(\ell-1)}$ by an unbounded factor. Indeed,
\[
 \frac{\ct(G)}{m^{2\ell}/(ab)^\ell}
 \le\frac{M r^\ell t^\ell}{(r^2Mt/N)^\ell}
 =O_{r,\ell}\left(\frac{N^\ell}{M^{\ell-1}}\right)
 =O_{r,\ell}\left(\frac1{\log N}\right)=o(1).\qedhere
\]
\end{proof}

\endgroup
\section*{Use of generative AI}
\begingroup\small
\addcontentsline{toc}{section}{Use of generative AI}
The key idea of approaching the listing problem (Theorem~\ref{thm:main}) through a generalized Tur\'an problem for paths (Theorem~\ref{thm:path}) originated with the authors, without the use of AI. The significance of this approach became particularly apparent when we subsequently disproved the conjecture of Jin and Zhou (Conjecture~\ref{conj:unbalanced}), on which a previously proposed approach to the listing problem relied. Before using AI, we also obtained a preliminary bound of the type stated in Theorem~\ref{thm:path}.

We subsequently made extensive use of AI models, both in developing the results and in writing the paper. With the help of Astra, we strengthened our preliminary bound to obtain Theorem~\ref{thm:path} and used it to develop the listing algorithm of Theorem~\ref{thm:main}. Astra also helped us obtain the constant-delay enumeration algorithm of Theorem~\ref{thm:delay} and suggested the connection to the work of Shangguan and Tamo~\cite{ST} on the Brown--Erd\H{o}s--S\'os problem that underlies our counterexample in Theorem~\ref{thm:counter}.

We used Astra to review the literature and check the references, and Opus to improve the readability of the manuscript. The authors take full responsibility for the contents of the paper, including its results, proofs and references.

\par\endgroup

\end{document}